\documentclass[11pt,letterpaper]{article}
\usepackage[margin=1.15in,letterpaper]{geometry}
\usepackage{setspace}
\usepackage{lmodern}
\usepackage[T1]{fontenc}
\usepackage{mathtools,amssymb,amsthm,booktabs,tabularx,array,graphicx,microtype,xcolor,float}
\usepackage[authoryear,round]{natbib}
\usepackage[font=small,labelfont=bf,labelsep=period,justification=centering]{caption}
\definecolor{algbg}{RGB}{242,247,253}
\definecolor{algborder}{RGB}{36,78,136}
\definecolor{alghead}{RGB}{31,68,120}
\newsavebox{\algboxcontent}
\newenvironment{algbox}[1]{%
  \def\algboxtitle{#1}%
  \begin{lrbox}{\algboxcontent}%
  \begin{minipage}{\dimexpr\linewidth-20pt-1.6pt\relax}%
}{%
  \end{minipage}%
  \end{lrbox}%
  \noindent\begingroup
  \setlength{\fboxsep}{0pt}%
  \setlength{\fboxrule}{0.8pt}%
  \fcolorbox{algborder}{algbg}{%
    \begin{minipage}{\dimexpr\linewidth-1.6pt\relax}%
      \colorbox{alghead}{%
        \parbox{\linewidth}{%
          \vspace{4.5pt}\hspace{10pt}\textcolor{white}{\bfseries\small\algboxtitle}\vspace{4.5pt}%
        }%
      }\par
      \vspace{6pt}%
      \hspace{10pt}\usebox{\algboxcontent}\hspace{10pt}\par
      \vspace{6pt}%
    \end{minipage}%
  }%
  \endgroup
}
\usepackage{hyperref}

\hypersetup{
  hidelinks,
  linkcolor=blue!45!black,
  citecolor=blue!45!black,
  urlcolor=blue!45!black,
  hypertexnames=false,
  bookmarksdepth=2,
  pdftitle={Deep Debiased Machine Learning: Practical Guide and Empirical Applications},
  pdfauthor={Victor Chernozhukov and Chengchun Shi},
  pdfsubject={Practical guide and empirical applications for higher-order deep debiasing}
}

\allowdisplaybreaks[2]
\newcommand{\E}{\mathrm{E}}
\newcommand{\Var}{\operatorname{Var}}

\newcommand{\SD}{\operatorname{SD}}
\newcommand{\R}{\mathbb{R}}

\newcommand{\norm}[1]{\lVert #1\rVert}

\newcommand{\ad}{\rightsquigarrow}
\newcommand{\ind}{\mathbf{1}}
\newcommand{\gh}{\widehat{g}}

\newcommand{\Kh}{\widehat{K}}
\newcommand{\thh}{\widehat{\theta}}
\newcommand{\calT}{\mathcal{T}}
\newcommand{\calH}{\mathcal{H}}

\numberwithin{equation}{section}
\theoremstyle{plain}

\theoremstyle{definition}

\newfloat{algorithm}{!htbp}{loa}
\floatname{algorithm}{Algorithm}

\begin{document}

\title{\textbf{Deep Debiased Machine Learning:\\ Practical Guide and Empirical Applications}\thanks{Revised December 13, 2026. Formal asymptotic theory, rate conditions, and proofs appear in the companion theoretical paper by \citet{cs2026nonlinear}, \emph{Higher-Order Deep Debiasing for Nonlinear Functionals of Regression}. We developed this paper in collaboration with Gemini Neon. The authors take full responsibility for its contents.}}

\author{Victor Chernozhukov\thanks{Department of Economics and Center for Statistics and Data Science, Massachusetts Institute of Technology, Cambridge, MA 02139, USA. Email: \texttt{vchern@mit.edu}.}
\and
Chengchun Shi\thanks{Department of Statistics, London School of Economics and Political Science, London WC2A 2AE, UK. Email: \texttt{C.Shi7@lse.ac.uk}.}}

\date{December 13, 2026}

\maketitle

\begin{abstract}
\noindent Smooth nonlinear functionals of conditional expectations arise throughout empirical economics, including treatment-effect dispersion, proxy-means poverty targeting, consumer welfare, and equilibrium markups. First-order debiased machine learning (see, e.g., \citealp{dml}, and prior references discussed therein) removes linear regularization bias but leaves quadratic and higher-order curvature bias unaddressed when first-stage regressions converge slowly. This companion guide translates the higher-order deep debiasing methods of \citet{cs2026nonlinear} into fast algorithms that scale linearly in sample size and evaluates them across four microeconometric datasets and data-calibrated simulations. Specifically, we study third-order U-statistic debiasing (DDML-U3), paired with exact delete-one jackknife standard errors and sensitivity intervals under explicit bias bounds, alongside Jensen-debiased leave-one-out updates (DDML-JLOO). In the 1991 SIPP 401(k) data, the estimated standard deviation of the effect of eligibility on the probability of holding more than \$25,000 in net financial assets rises from $2.11$ percentage points with first-order DML to $5.85$ with DDML-U3. In simulations calibrated to inverse-hyperbolic-sine transformed wealth, DDML-U3 reduces the RMSE of estimated effect dispersion by $44\%$. In the 1995 UK Family Expenditure Survey, stabilized DDML-JLOO estimates that seven budget shares and an indicator for children explain $30.8\%$ of poverty entropy, compared with $22.9\%$ for DML, and lowers calibrated RMSE by $55\%$. Applications to 2001 US gasoline demand and Berry--Levinsohn--Pakes automobile demand illustrate low-curvature welfare benchmarks and structural demand indices.
\end{abstract}


\newpage

\section{Introduction}\label{sec:intro}

Many parameters of interest in empirical economics take the form of smooth nonlinear functionals of an unknown conditional expectation. Examples include the dispersion of conditional average treatment effects across households, the information value of consumption shares for targeting anti-poverty transfers, exact welfare changes from commodity taxation, and equilibrium market indices in differentiated-product demand. Estimating such targets typically proceeds in two steps: first, approximating a conditional expectation $g_0(x) := \E[Y \mid X = x]$ by machine learning, and second, averaging a smooth nonlinear function of that regression,
\begin{equation}\label{eq:target}
 \theta_0 := \E[\phi(W, g_0)].
\end{equation}
In applied work, this framework covers both direct functionals of predicted outcomes, such as the variance of predicted earnings or the predictability of household poverty, and counterfactual contrasts across treatment arms, such as the dispersion of treatment effects across households under standard unconfoundedness and overlap.

Standard first-order debiased machine learning (see, e.g., \citealp{dml}, \citealp{ceink2022}, and prior references discussed therein), hereafter DML, applies to both linear and smooth nonlinear targets. A cross-fitted residual correction removes the first-order effect of regression error. Measuring treatment-effect heterogeneity, however, is intrinsically nonlinear: quantifying how widely conditional average treatment effects (CATE) $\tau_0(X)$ vary across households requires estimating the second moment $\E[\tau_0(X)^2]$ (and hence $\Var(\tau_0(X)) = \E[\tau_0(X)^2] - \E[\tau_0(X)]^2$). Expanding the second moment around $\widehat\tau$ gives a linear term and a nonnegative squared error $(\tau_0(X)-\widehat\tau(X))^2$. First-order DML removes the linear part of the regularization error but leaves this quadratic term, along with higher-order curvature terms, unaddressed when covariates are rich and the first-stage regression converges slowly. For a direct functional, this curvature bias is nonpositive for convex functions such as squared predictions and nonnegative for concave functions such as conditional entropy.

In applied work, these omitted curvature terms can materially alter substantive conclusions. In our primary application to 401(k) eligibility in the 1991 Survey of Income and Program Participation (SIPP), first-order DML estimates the CATE standard deviation for the probability of holding more than \$25,000 in net financial assets at $2.11$ percentage points (SE $4.00$), and for inverse-hyperbolic-sine transformed net financial assets at $0.0893$ (SE $0.0765$). Third-order deep debiasing (DDML-U3) yields a CATE standard deviation of $5.85$ percentage points (SE $1.03$) on high-wealth status and $0.1771$ (SE $0.0260$) on transformed wealth. Because delta-method standard errors for a standard deviation apply only at positive dispersion, we test effect homogeneity separately using covariate moments.

The purpose of this companion guide is twofold. First, Section~\ref{sec:guide} translates the higher-order deep debiasing methodology of \citet{cs2026nonlinear} into a practical workflow for applied researchers. We illustrate curvature bias through a quadratic variance example, explain how to extract a small set of cross-fitted basis functions from the first-stage machine-learning residuals to capture the missing curvature, and provide two fast drop-in estimators that run in seconds: a third-order debiased estimator (DDML-U3) with jackknife standard errors for general smooth targets, and a stabilized leave-one-out variant (DDML-JLOO) for bounded probabilities near $0$ or $1$, together with sensitivity intervals under explicit bounds on the remaining bias. Supporting algebraic formulas are deferred to Appendix~\ref{app:implementation}. Replication code and a standalone Python implementation (\texttt{ddml}) of Algorithms~\ref{alg:ddml-u3} and~\ref{alg:ddml-jloo} are provided in the companion replication repository.

Second, Sections~\ref{sec:sipp}--\ref{sec:blp} evaluate this workflow across four empirical microeconometric datasets and data-calibrated simulations, illustrating when deep debiasing changes empirical conclusions and when standard DML is already sufficient. Section~\ref{sec:sipp} studies 401(k) wealth heterogeneity and CATE dispersion in the 1991 SIPP \citep{pvw1995,dml}, showing how DDML-U3 changes the estimated magnitude of dispersion. Section~\ref{sec:ukfes} examines proxy-means poverty targeting in the 1995 UK Family Expenditure Survey \citep{bck2007}, where predicted probabilities approach $0$ or $1$ and stabilized DDML-JLOO cuts calibrated estimation error by more than half. Section~\ref{sec:usgas} analyzes a 20\% gasoline tax in the 2001 US National Household Travel Survey \citep{bhp2012} as a nearly linear consumer-surplus benchmark where first-order DML is already close to unbiased, while deep debiasing still reduces bias on residual variance and heavy-driver targeting entropy. Section~\ref{sec:blp} shows how deep debiasing pairs with structural instrumental-variables demand and Bertrand markups in the \citet{blp1995} automobile data to evaluate a nonlinear welfare index. Section~\ref{sec:conclusion} synthesizes the Monte Carlo evidence across all four studies and summarizes practical guidance for applied work. Throughout, flexible machine-learning first stages are compared against standard linear or logistic baselines where informative.

\section{Methodology and Practical Workflow}\label{sec:guide}

We begin with the intuition behind higher-order curvature bias using a concrete variance target, then extend to general smooth functionals and present fast, self-contained algorithms that scale linearly in sample size. In~\eqref{eq:target}, $W$ denotes the observed data vector: for a direct functional, $W = (Y, X)$ and $\phi(W, g) = \phi(X, g(X))$, while for a counterfactual arm with binary treatment $D \in \{0,1\}$ and controls $Z$, $W = (Y, D, Z)$ and the target averages $\phi(Z, g_0(d, Z))$ over the marginal distribution of $Z$, where $g_0(d, z) := \E[Y \mid D = d, Z = z]$. Throughout this section, let $n$ denote the full sample size, and consider an evaluation fold $I_\ell$ of size $n_\ell := |I_\ell|$ after fitting a pilot regression $\gh$ on the complementary training fold $\calT_{-\ell}$. In practice, we repeat the calculation across $K$ cross-fitting folds (using $K = 2$ folds in our moderate-sample applications so each evaluation fold stays large enough for pairwise and triple residual corrections to remain stable) and average the fold estimates with weights $n_\ell / n$.

\subsection{Why first-order DML falls short}\label{sec:why-dml}

To see the core problem in three lines, suppose we want to estimate the second moment $\theta_0 = \E[g_0(X)^2]$, which is the key nonlinear ingredient in treatment-effect dispersion $\SD(\tau_0(X)) = \{\E[\tau_0(X)^2] - \E[\tau_0(X)]^2\}^{1/2}$. Write the pilot's regression error as $r(x) := g_0(x) - \gh(x)$ and the observable residual as $\widehat{\varepsilon}_i := Y_i - \gh(X_i)$, so that $\E[\widehat{\varepsilon}_i \mid X_i, \calT_{-\ell}] = r(X_i)$. Expanding $g_0(X)^2 = (\gh(X) + r(X))^2$ gives
\[
 g_0(X)^2 = \gh(X)^2 + 2\gh(X)\,r(X) + r(X)^2.
\]
The plug-in estimator averages $\gh(X_i)^2$. First-order DML adds the linear residual correction $2\gh(X_i)\widehat{\varepsilon}_i$, which removes the middle term $2\gh(X)r(X)$ in expectation. What remains is a nonpositive bias equal to $-\E[r(X)^2 \mid \calT_{-\ell}]$. This shortfall in the second moment can attenuate estimated dispersion.

The same geometry governs any smooth direct functional $\theta_0 = \E[\phi(g_0(X))]$. Expanding $\phi(g_0(X)) = \phi(\gh(X) + r(X))$ around the pilot prediction $\gh(X)$ yields
\begin{equation}\label{eq:taylor-intuition}
 \phi(g_0(X)) = \phi(\gh(X)) + \phi'(\gh(X))\,r(X) + \frac{1}{2}\phi''(\gh(X))\,r(X)^2 + \frac{1}{6}\phi'''(\gh(X))\,r(X)^3 + \cdots.
\end{equation}
In what follows, bias means the expected estimator minus its target, so Taylor terms omitted from the estimator enter its bias with a negative sign. First-order DML averages the tangent approximation $\phi(\gh(X_i)) + \phi'(\gh(X_i))\widehat{\varepsilon}_i$. Its leading conditional bias is $-\tfrac{1}{2}\E[\phi''(\gh)\,r^2 \mid \calT_{-\ell}]$. Consequently, first-order DML underestimates globally convex functionals (such as variance, exponential consumer surplus, or log-sum welfare) and overestimates globally concave functionals (such as conditional Shannon entropy).

Estimating the missing quadratic term $\tfrac{1}{2}\E[\phi''(\gh)\,r^2]$ from the evaluation fold requires avoiding own-observation noise bias. Replacing $r(X_i)^2$ by $\widehat{\varepsilon}_i^2$ fails because $\E[\widehat{\varepsilon}_i^2 \mid X_i] = r(X_i)^2 + \Var(Y_i \mid X_i)$, which adds the irreducible outcome noise variance. Instead, we predict observation $i$'s missing regression error via a leave-one-out kernel average of the \emph{other} observations' residuals ($j \ne i$ in $I_\ell$), using a small set of basis functions $b(x) \in \R^k$. In mathematical statistics, the linear span of these basis functions is called the \emph{working space} $\calH_k$: a low-dimensional regression dictionary chosen to capture the main patterns missed by the pilot $\gh$. Using $\calH_k$, the leave-one-out error prediction is
\begin{equation}\label{eq:r-loo}
 \widehat{r}_{(-i)}(X_i) := \frac{1}{n_\ell - 1}\sum_{\substack{j \in I_\ell \\ j \ne i}} \Kh(X_i, X_j)\,\widehat{\varepsilon}_j, \qquad \Kh(x, x') := b(x)' M b(x'),
\end{equation}
where $M \in \R^{k \times k}$ is the regularized inverse Gram matrix of $b(X)$ estimated on the training fold $\calT_{-\ell}$, so that $\Kh(X_i, X_j)$ plays the role of a standard ridge hat-matrix weight. Conditional on $\calT_{-\ell}$ and $X_i$, the leave-one-out records $j \ne i$ are independent of observation $i$, so $\widehat{\varepsilon}_i$ and $\widehat{r}_{(-i)}(X_i)$ share no outcome noise. The conditional expectation of $\widehat{r}_{(-i)}(X_i)$ is $(Tr)(X_i)$, where $(Tv)(x) := \E[\Kh(x, X)v(X) \mid \calT_{-\ell}]$ is the fitted kernel operator, which coincides with the population orthogonal projection onto $\calH_k$ when $M$ equals the inverse population Gram matrix (and differs slightly under ridge regularization or finite-sample Gram estimation).

Second-order deep debiasing (DDML-U2) adds $\tfrac{1}{2n_\ell}\sum_{i \in I_\ell} \phi''(\gh_i)\widehat{\varepsilon}_i \widehat{r}_{(-i)}(X_i)$ to the DML score. Its remaining quadratic bias is $-\tfrac{1}{2}\E[\phi''(\gh)\,r(r - Tr) \mid \calT_{-\ell}]$, which vanishes if the working space predicts $r$ perfectly ($Tr = r$). Two limitations motivate moving to third order. First, DDML-U2 still leaves the cubic term in~\eqref{eq:taylor-intuition} uncancelled. Second, in a counterfactual arm with estimated propensity $\widehat{p}_d(Z)$, DDML-U2 leaves mixed bias involving the propensity error $a(Z) := p_d(Z)/\widehat{p}_d(Z) - 1$ and the regression error $r$.

Third-order deep debiasing (DDML-U3) addresses both limitations via the exact algebraic identity $r^2 = 2r(Tr) - (Tr)^2 + (r - Tr)^2$. Doubling the pairwise correction estimates $2r(Tr)$, while pairing two distinct other observations $(j, l)$ with $j \ne l$ estimates $(Tr)^2$ with weight $-\phi''(\gh_i)/2$, leaving the squared reproduction error $(r - Tr)^2$; when curvature has a constant sign, the remaining quadratic bias therefore has a known sign (even though its magnitude can occasionally exceed that of DDML-U2). The same distinct-pair product simultaneously estimates the cubic correction:
\begin{equation}\label{eq:u3-intuition}
\begin{aligned}
 &\frac{1}{6n_\ell}\sum_{i \in I_\ell} \phi'''(\gh(X_i))\,\widehat{\varepsilon}_i\,\widehat{r}_{(-i)}^{(2)}(X_i), \\
 &\widehat{r}_{(-i)}^{(2)}(X_i) := \frac{1}{(n_\ell - 1)(n_\ell - 2)}\sum_{\substack{j, l \in I_\ell \setminus \{i\} \\ j \ne l}} \Kh(X_i, X_j)\Kh(X_i, X_l)\,\widehat{\varepsilon}_j\widehat{\varepsilon}_l.
\end{aligned}
\end{equation}
Excluding $j = l$ ensures that $\E[\widehat{r}_{(-i)}^{(2)}(X_i) \mid X_i, \calT_{-\ell}] = (Tr)^2(X_i)$ with zero own-noise contamination. When $Tr = r$, the direct cubic bias vanishes, and with the corresponding arm operator and chain correction, the leading mixed remainder is fourth-order in the regression and propensity errors.

Our second estimator, DDML-JLOO, takes an even more direct route. Rather than correcting a biased pilot with a Taylor polynomial, it updates each observation's predicted value using the leave-one-out residual prediction,
\begin{equation}\label{eq:g-loo}
 \gh_{(-i)}(X_i) := \gh(X_i) + \widehat{r}_{(-i)}(X_i),
\end{equation}
and plugs that updated prediction directly into the standard first-order DML score. Conditional on $\calT_{-\ell}$ and $X_i$, this updated fit is centered at $\tilde{u}_i := \gh(X_i) + (Tr)(X_i)$, which leaves the population prediction error $r-Tr$. Because $\gh_{(-i)}(X_i)$ is noisy, however, plugging it into a curved function contributes a leading Jensen term under exact reproduction of $-\tfrac{1}{2}\phi''(\tilde{u}_i)\Var(\gh_{(-i)} \mid X_i, \calT_{-\ell})$. DDML-JLOO estimates this conditional update variance directly from the sample variance of the leave-one-out terms and adds the correction back (Algorithm~\ref{alg:ddml-jloo}). As our UK poverty application demonstrates, evaluating the score at the updated fit makes stabilized DDML-JLOO especially effective when $\phi$ has steep curvature near domain boundaries (such as Shannon entropy for probabilities near $0$ or $1$), where a third-order Taylor polynomial around a biased pilot can overshoot.

\subsection{Constructing the working space \texorpdfstring{$\calH_k$}{Hk} in practice}\label{sec:working-space}

The performance of both DDML-U3 and DDML-JLOO hinges on choosing a low-dimensional working space $\calH_k$ (the small set of basis functions $b(x)$ used to predict pilot residuals) that captures the main directions of pilot regression error $r = g_0 - \gh$ without inflating variance. Inside each training fold $\calT_{-\ell}$, we construct $\calH_k$ in three practical steps.

First, guard against heavy-tailed covariates. Raw polynomial terms can explode on isolated survey observations and produce extreme regression leverage $\Kh(X_i, X_i) = b(X_i)' M b(X_i)$. In our 1995 UK FES sample, for instance, standardized log head earnings reach nearly seven standard deviations below the mean. We therefore apply smooth bounded transformations (such as $\tanh$-winsorized coordinates and bounded spline or radial basis functions) when forming residual-learning dictionaries, and we inspect $\max_i \Kh(X_i, X_i)$ directly on the evaluation fold as a routine diagnostic.

Second, learn complementary residual directions from \emph{nested inner out-of-fold residuals} on $\calT_{-\ell}$. Fitting residual predictors on the same observations used to train $\gh$ makes in-sample residuals artificially small, so we split $\calT_{-\ell}$ into two inner halves, generate honest out-of-fold pilot predictions $\gh_{\rm oof}$, form inner residuals $\varepsilon_{{\rm oof}, i} := Y_i - \gh_{\rm oof}(X_i)$, and fit two complementary residual learners: a cross-validated ridge regression $\widehat{f}_{\rm ridge}$ on the bounded feature dictionary and a regularized depth-2 gradient-boosted tree ensemble $\widehat{f}_{\rm gbt}$ on the raw covariates. Combining a smooth ridge learner with shallow trees captures both global curvature and threshold or interaction structure missed by the pilot. Throughout our empirical studies, we contrast two working spaces:
\begin{enumerate}\setlength{\itemsep}{2pt}
\item A parsimonious four-dimensional space $\calH_4$, spanned by an intercept, the standardized pilot prediction $\gh$, and the two standardized residual directions $(\widehat{f}_{\rm ridge}, \widehat{f}_{\rm gbt})$.
\item An enriched space $\calH_{\mathrm{lin}+f}$, which augments $\calH_4$ with the standardized (and bounded) covariate coordinates specified in each application.
\end{enumerate}

Third, form the regularized inverse Gram matrix on $\calT_{-\ell}$ and apply endpoint stabilization when required. For a direct functional, we set $M := (\widehat{\Sigma} + \eta I)^{-1}$ with a small ridge penalty $\eta > 0$ (typically $\eta \in [0.002, 0.01]$ after standardizing basis coordinates) and $\widehat{\Sigma} := |\calT_{-\ell}|^{-1}\sum_{i \in \calT_{-\ell}} b_i b_i'$. For a counterfactual arm $D = d$, we form the arm-specific matrix $\widehat{\Sigma}_d := |\calT_{-\ell}|^{-1}\sum_{i \in \calT_{-\ell}} \ind\{D_i = d\} b_i b_i'$ using the full training count in the denominator rather than the arm count. Dividing by the full training count incorporates the treatment-arm share directly into the weights and matches the evaluation-fold average, so $\Kh_d$ avoids estimating a separate propensity score inside the kernel. For bounded-domain functionals such as binary Shannon entropy, we clip probability updates to $[0.02, 0.98]$ in the stabilized JLOO estimator and assess sensitivity to stabilization in the applications below. The smooth-update theory applies to clipped JLOO when clipping is negligible at the inferential scale; otherwise inference requires a separate analysis of the stabilized score (and the U3 jackknife applies only to DDML-U3).

\subsection{Fast \texorpdfstring{$O(nk^2)$}{O(nk2)} algorithms and bias-aware inference}\label{sec:algorithms}

A naive sum over all observation triples $(i, j, l)$ in DDML-U3 would require $O(n^3)$ operations and become infeasible even for a few thousand households. Because $\Kh(x, x') = b(x)' M b(x')$ has low rank $k$, both the point estimate and all $n_\ell$ exact delete-one jackknife estimates on fold $\ell$ collapse to simple $k$-dimensional sums running in $O(n_\ell k^2)$ operations and $O(n_\ell k + k^2)$ memory (requiring $n_\ell \ge 3$ for the point estimate and $n_\ell \ge 4$ for the jackknife variance), and hence $O(n k^2)$ overall, which runs in under a second on a standard laptop. Algorithms~\ref{alg:ddml-u3} and~\ref{alg:ddml-jloo} give self-contained implementations for both direct and counterfactual-arm functionals. The exact counterfactual chain-deletion formula $\Delta C_{3,s}$ is recorded in Appendix~\ref{app:chain}.

\begin{algorithm}[!htbp]
\centering
\begin{algbox}{Algorithm 1: DDML-U3 and Exact $O(nk^2)$ Delete-One Jackknife SE}
\footnotesize\setlength{\abovedisplayskip}{2pt}\setlength{\belowdisplayskip}{2pt}\setlength{\jot}{1pt}
\textbf{Inputs:} Cross-fitted evaluation fold $I_\ell$ of size $n_\ell := |I_\ell| \ge 4$ with outcomes $Y_i$, pilot predictions $\gh_i := \gh(X_i)$, basis rows $b_i := b(X_i) \in \R^k$, regularized inverse Gram matrix $M \in \R^{k \times k}$ from $\calT_{-\ell}$, and derivatives $(\phi, \phi', \phi'', \phi''')$. For a counterfactual arm $D = d$, also supply arm indicators $D_{d,i} := \ind\{D_i = d\}$, arm-specific $M_d$, and inverse-propensity weights $\widehat{\alpha}_i := D_{d,i}/\widehat{p}_d(Z_i)$ (for direct functionals, set $D_{d,i} = \widehat{\alpha}_i = 1$).
\begin{enumerate}\setlength{\itemsep}{2pt}
\item \emph{Factored kernel summaries ($O(n_\ell k^2)$):} In arm $d$ take $M = M_d$ and $b_i = b_d(Z_i)$. For each $i \in I_\ell$, set $\widehat{\varepsilon}_i := Y_i - \gh_i$, $e_i := D_{d,i}\widehat{\varepsilon}_i$, and $u_i := e_i M b_i \in \R^k$. Form $S_1 := \sum_{j \in I_\ell} u_j \in \R^k$, $S_2 := \sum_{j \in I_\ell} u_j u_j' \in \R^{k \times k}$, and $\delta_i := b_i' u_i$. Compute for each $i \in I_\ell$:
 \[
  A_i := b_i' S_1 - \delta_i, \qquad Q_i := b_i' S_2 b_i - \delta_i^2, \qquad J_i := A_i^2 - Q_i.
 \]
\item \emph{First-, second-, and third-order scores:} Set $A_{\mathrm{bal},i} := \widehat{\alpha}_i - 1$ (zero for direct functionals) and evaluate:
 \begin{align*}
  s_{1,i} &:= \phi(\gh_i) + \widehat{\alpha}_i \phi'(\gh_i)\widehat{\varepsilon}_i, \\
  h_i &:= -2 A_{\mathrm{bal},i}\phi'(\gh_i) + \widehat{\alpha}_i\phi''(\gh_i)\widehat{\varepsilon}_i, \\
  w_i &:= -\Bigl(\tfrac{1}{2} + A_{\mathrm{bal},i}\Bigr)\phi''(\gh_i) + \tfrac{1}{6}\widehat{\alpha}_i\phi'''(\gh_i)\widehat{\varepsilon}_i.
 \end{align*}
 For direct functionals these simplify to $h_i = \phi''(\gh_i)\widehat{\varepsilon}_i$ and $w_i = -\phi''(\gh_i)/2 + \phi'''(\gh_i)\widehat{\varepsilon}_i/6$.
\item \emph{Point estimates on fold $\ell$:} Sum $G_1 := \sum_{i \in I_\ell} s_{1,i}$, $G_2 := \sum_{i \in I_\ell} h_i A_i$, and $G_3 := \sum_{i \in I_\ell} w_i J_i$, and set
 \[
  \thh_\ell^{(1)} := \frac{G_1}{n_\ell}, \qquad \thh_\ell^{(2)} := \thh_\ell^{(1)} + \frac{G_2}{2n_\ell(n_\ell-1)}, \qquad \thh_\ell^{(3)} := \thh_\ell^{(1)} + \frac{G_2}{n_\ell(n_\ell-1)} + \frac{G_3}{n_\ell(n_\ell-1)(n_\ell-2)}.
 \]
 (The same $G_2 / \{2n_\ell(n_\ell-1)\}$ formula applies to both direct and counterfactual-arm DDML-U2. For counterfactual-arm DDML-U3, add the factored $O(n_\ell k^2)$ chain term $C_3 / \{n_\ell(n_\ell-1)(n_\ell-2)\}$ given in Appendix~\ref{app:chain}.)
\item \emph{Exact $O(n_\ell k^2)$ delete-one jackknife variance:} Compute $v_h := \sum_{j \in I_\ell} h_j b_j \in \R^k$, $v_{wA} := \sum_{j \in I_\ell} (w_j A_j) b_j \in \R^k$, and $M_{wBB} := \sum_{j \in I_\ell} w_j b_j b_j' \in \R^{k \times k}$. Observation $i$'s exact contributions to $G_2$ and $G_3$ are
 \begin{align*}
  \Delta G_{2,i} &:= h_i A_i + u_i' v_h - h_i \delta_i, \\
  \Delta G_{3,i} &:= w_i J_i + 2(u_i' v_{wA} - w_i A_i \delta_i) - 2(u_i' M_{wBB} u_i - w_i \delta_i^2).
 \end{align*}
 Form each leave-one-out estimate
 \[
  \thh_{\ell,(-i)}^{(3)} := \frac{G_1 - s_{1,i}}{n_\ell - 1} + \frac{G_2 - \Delta G_{2,i}}{(n_\ell - 1)(n_\ell - 2)} + \frac{G_3 - \Delta G_{3,i}}{(n_\ell - 1)(n_\ell - 2)(n_\ell - 3)}
 \]
 (replacing $G_3 - \Delta G_{3,i}$ by $G_3 + C_3 - \Delta G_{3,i} - \Delta C_{3,i}$ for counterfactual arms, see Appendix~\ref{app:chain}) and fold jackknife variance $\widehat{V}_{{\rm jack},\ell}^{(3)} := \frac{n_\ell - 1}{n_\ell}\sum_{i \in I_\ell} (\thh_{\ell,(-i)}^{(3)} - \overline{\thh}_{\ell,(-\cdot)}^{(3)})^2$.
\item \emph{Cross-fit aggregation:} With total sample size $n := \sum_{\ell=1}^K n_\ell$, average $\thh^{(3)} := \sum_{\ell=1}^K (n_\ell / n)\thh_\ell^{(3)}$ and pool standard errors as $\widehat{\mathrm{SE}}_{\rm U3} := \{\sum_{\ell=1}^K (n_\ell / n)^2 \widehat{V}_{{\rm jack},\ell}^{(3)}\}^{1/2}$.
\end{enumerate}
\end{algbox}
\caption{Self-contained $O(nk^2)$ implementation of DDML-U3 (alongside DML and DDML-U2) and exact delete-one jackknife standard errors.}
\label{alg:ddml-u3}
\end{algorithm}

\begin{algorithm}[!htbp]
\centering
\begin{algbox}{Algorithm 2: DDML-JLOO (Direct and Counterfactual Arms)}
\footnotesize
\textbf{Inputs:} Use the fold, pilot, weights, and leaf sums $(A_i, Q_i)$ from Algorithm~\ref{alg:ddml-u3}. Set $m_\ell := n_\ell - 1$.
\begin{enumerate}\setlength{\itemsep}{2pt}
\item For each observation $i \in I_\ell$, form the leave-one-out regression update and its nonnegative centered leaf-average variance estimate:
 \[
  \gh_{(-i)} := \gh_i + \frac{A_i}{m_\ell}, \qquad
  \widehat{v}_{(-i)} := \frac{\max(Q_i - A_i^2 / m_\ell, \, 0)}{m_\ell(m_\ell - 1)}.
 \]
\item Evaluate the Jensen-corrected score
 \[
  s_{{\rm JLOO},i} := \phi(\gh_{(-i)}) + \widehat{\alpha}_i \phi'(\gh_{(-i)})(Y_i - \gh_{(-i)}) + \Bigl(\widehat{\alpha}_i - \frac{1}{2}\Bigr)\phi''(\gh_{(-i)})\,\widehat{v}_{(-i)},
 \]
 average over the fold, and pool across folds with weights $n_\ell / n$. If the estimator stabilizes $\gh_{(-i)}$ by clipping, evaluate all three score terms at the stabilized update while keeping the centered leaf variance $\widehat{v}_{(-i)}$ of the raw update. For direct functionals $\widehat{\alpha}_i = 1$, so the curvature coefficient is $1/2$. All reported jackknife standard errors in this guide correspond to DDML-U3 (Algorithm~\ref{alg:ddml-u3}).
\end{enumerate}
\end{algbox}
\caption{Jensen-debiased leave-one-out updates for a direct functional or a single counterfactual arm.}
\label{alg:ddml-jloo}
\end{algorithm}

For contrasts between two arms or smooth functions of multiple moments (such as $\SD(\tau_0)$), we apply the same delete-one household index simultaneously to every component within each fold to capture their sampling covariance. Because a finite-dimensional working space cannot eliminate $100\%$ of approximation error in every application, we also pair DDML-U3 with \emph{one-sided bias-aware sensitivity intervals}. Whenever $\phi''$ has a known sign, the remaining quadratic bias $-\tfrac{1}{2}\E[\phi''(\gh)\{(I - T)r\}^2 \mid \calT_{-\ell}]$ also has a known sign. For a convex direct target the curvature allowance widens the upper endpoint, for a concave one it widens the lower endpoint, and for a counterfactual arm a symmetric propensity-error allowance is added to both endpoints (with coverage depending on the assumed bias budgets and sampling approximation). Exact formulas for direct and counterfactual-arm sensitivity radii appear in Appendix~\ref{app:sensitivity}.

\section{401(k) Eligibility and Wealth Heterogeneity in the 1991 SIPP}\label{sec:sipp}

Evaluating employer-sponsored 401(k) retirement plans requires understanding not only the average wealth effect of eligibility, as studied in \citet{pvw1995} and \citet{dml}, but also how widely those gains vary across households. Policy decisions regarding automatic enrollment or targeted matching subsidies depend directly on treatment-effect dispersion: a positive average effect can conceal substantial heterogeneity in which some households accumulate large balances while others experience modest gains.

In this application, measuring treatment-effect dispersion illustrates the practical consequences of curvature bias in first-order DML. In the 1991 SIPP the DDML-U3 dispersion estimates for both wealth outcomes exceed half the corresponding mean effect.

\subsection{Data, identification, and target parameters}\label{sec:sipp-setup}

We analyze the $n = 9{,}915$ households in the 1991 Survey of Income and Program Participation (SIPP) sample of \citet{pvw1995} and \citet{dml}. We observe employer 401(k) eligibility $D \in \{0,1\}$ (37.1\% of households), actual 401(k) participation $P \in \{0,1\}$ (26.2\%), net total financial assets $Y$, and nine household covariates $X$: family income, age, education, family size, marital status, two-earner status, defined-benefit pension coverage, IRA participation, and home ownership.

Following \citet{pvw1995}, identification rests on conditional exchangeability and overlap for employer eligibility $D$ given observed household characteristics $X$. Comparing eligible and ineligible households with identical covariates identifies the intent-to-treat (ITT) effect of eligibility on wealth, $\tau_0(x) := g_1(x) - g_0(x)$, where $g_d(x) := \E[Y \mid D = d, X = x]$, and its population average $\mu := \E[\tau_0(X)]$. Because only eligible workers can enroll in a 401(k) plan, compliance is one-sided ($P = 0$ whenever $D = 0$), which automatically satisfies the Imbens--Angrist monotonicity condition $P(1) \ge P(0)$. In the raw sample, 70.5\% of eligible households participate, corresponding to a covariate-adjusted first-stage take-up rate of 69.0\%. Under the additional exclusion restriction that eligibility affects financial wealth only through participation, dividing the ITT effect by the covariate-adjusted first stage identifies the local average treatment effect (IV-LATE) for workers induced to participate by eligibility.

To move beyond averages and quantify heterogeneity across the entire covariate distribution, we measure the standard deviation of the conditional average treatment effect in the same units as the mean effect:
\begin{equation}\label{eq:cate-sd}
 s_0 := \SD(\tau_0(X)) = \{\theta_{\rm sq} - \mu^2\}^{1/2},
 \qquad \theta_{\rm sq} := \E[\tau_0(X)^2].
\end{equation}
We first report average and income-quartile ITT and IV-LATE effects in thousands of 1991 dollars to establish the economic magnitudes. Because raw financial wealth has an extreme right tail that dominates squared moments, we evaluate full-distribution CATE dispersion on two well-behaved wealth outcomes: an indicator for holding more than \$25,000 in net financial assets, and the inverse hyperbolic sine transformation $\operatorname{asinh}(\text{net financial assets} / \$10{,}000)$, which behaves linearly for modest balances and logarithmically in the upper tail while accommodating zero and negative net assets. For transformed wealth we also evaluate a smoothed policy value $\E[\phi_{\rm pol}(\tau_0(X))]$, where $\phi_{\rm pol}(t) := \lambda \log(1 + \exp((t - c)/\lambda))$ with $c = \lambda = 0.20$ (roughly two-thirds of the average treatment effect) approximates the expected net gain $\max(t - c, 0)$ from targeting plan expansion to households whose expected gain exceeds an administrative threshold $c$. Finally, among the $n_1 = 3{,}682$ eligible households, we measure the conditional Shannon entropy $\E[H(\Pr(P = 1 \mid D = 1, X))]$ of 401(k) take-up, where $H(p) := -p \log p - (1 - p)\log(1 - p)$ is binary Shannon entropy (with marginal entropy $H_0 := H(\E[Y])$ for a binary outcome $Y$), to assess how predictable enrollment is from observable demographics.

Throughout our four empirical studies, the nonlinear pilot learner is a partially linear neural network (PLNN) with 16 hidden $\tanh$ units, contrasted with linear or logistic baselines where informative. To apply scalar deep debiasing to the two-arm contrast $\tau_0(x)$, we fit the two outcome regressions $(\gh_1, \gh_0)$ and the eligibility propensity $\widehat{e}(x)$ on each outer training fold (using least squares for both wealth outcomes, including the indicator, and clipping $\widehat{e}$ to $[0.05, 0.95]$) and construct the standard doubly robust (AIPW) pseudo-outcome $U$ on the held-out fold. Because $\E[U \mid X] = \tau_0(X)$ up to second-order nuisance products, the difference $U - \widehat{\tau}(X)$ plays the exact role of the evaluation residual $Y - \gh(X)$ in Algorithms~\ref{alg:ddml-u3} and~\ref{alg:ddml-jloo}. We pool the fold estimates of $\theta_{\rm sq}$ and $\mu$ to form $\widehat{s} := \sqrt{\max(0, \widehat{\theta}_{\rm sq} - \widehat{\mu}^2)}$, and on the positive interior $\widehat{s} > 0$ obtain its standard error by applying the delta-method gradient $(1, -2\widehat{\mu})/(2\widehat{s})$ to the paired delete-one jackknife covariance of $(\widehat{\theta}_{\rm sq}, \widehat{\mu})$. For the quadratic functional $\theta_{\rm sq}$, centered DDML-JLOO coincides algebraically with DDML-U3. Formal regularity conditions for the pseudo-outcome and details of the unclipped entropy check are given in Appendix~\ref{app:sipp-drift}.

\subsection{From income-quartile averages to full-distribution dispersion}\label{sec:sipp-results}

\begin{figure}[!htbp]
\centering
\includegraphics[width=0.96\linewidth]{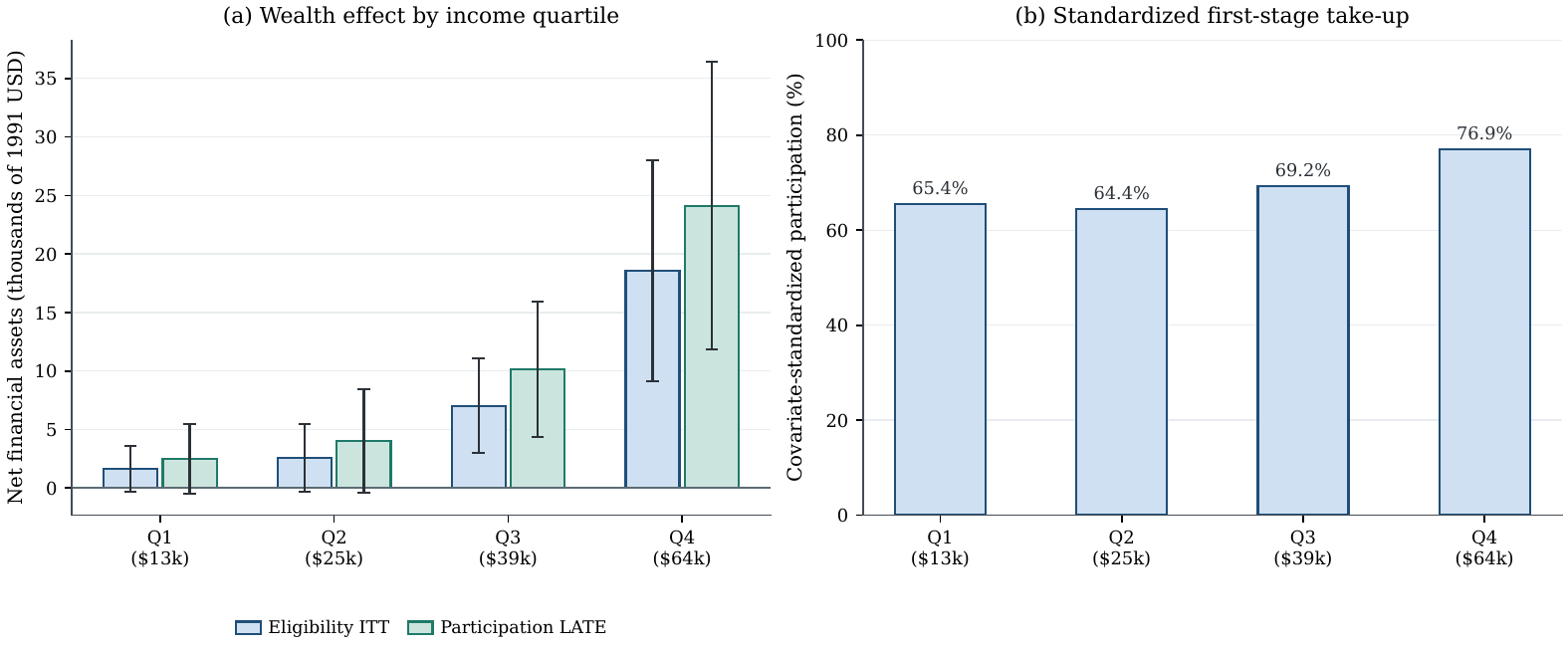}
\caption{1991 SIPP 401(k) income heterogeneity ($n = 9{,}915$, PLNN). (a) Intent-to-treat (401(k) eligibility) and IV-LATE (participation instrumented by eligibility) effects on net financial assets in thousands of 1991 USD across income quartiles, with 95\% confidence intervals. (b) Covariate-adjusted first-stage effect of eligibility on participation by income quartile.}
\label{fig:401k-het}
\end{figure}

Figure~\ref{fig:401k-het} and Table~\ref{tab:401k-quartiles} establish the baseline pattern of wealth gains across the income distribution. Across all $9{,}915$ households, 401(k) eligibility raises net financial assets by \$7,460 (SE \$1,390). Scaling by the 69.0\% covariate-adjusted first stage yields an average participation effect (IV-LATE) of \$10,800 (SE \$2,010). Splitting the sample by family income quartiles reveals a steep gradient. In the bottom income quartile (median income \$13,499), the IV-LATE is \$2,500 (SE \$1,520) with a 65.4\% first stage. Participation gains rise to \$4,020 (SE \$2,260) in the second quartile, \$10,150 (SE \$2,950) in the third quartile, and \$24,130 (SE \$6,270) in the top quartile (median income \$64,203), where take-up also climbs to 76.9\%.

\begin{table}[!htbp]
\centering
\caption{1991 SIPP 401(k): Income-quartile ITT and IV-LATE on net financial assets ($n = 9{,}915$).}
\label{tab:401k-quartiles}
\footnotesize\setlength{\tabcolsep}{4pt}
\begin{tabular}{@{}lrrrrrr@{}}
\toprule
Income quartile (median) & $n$ & ITT (\$k) & (SE) & First stage & IV-LATE (\$k) & (SE) \\
\midrule
Overall sample & 9,915 & $+7.46$ & (1.39) & 69.0\% & $+10.80$ & (2.01) \\
\midrule
Q1 (Lowest, \$13,499) & 2,478 & $+1.64$ & (1.00) & 65.4\% & $+2.50$ & (1.52) \\
Q2 (\$25,350) & 2,479 & $+2.59$ & (1.47) & 64.4\% & $+4.02$ & (2.26) \\
Q3 (\$38,925) & 2,479 & $+7.02$ & (2.06) & 69.2\% & $+10.15$ & (2.95) \\
Q4 (Highest, \$64,203) & 2,479 & $+18.57$ & (4.83) & 76.9\% & $+24.13$ & (6.27) \\
\bottomrule
\end{tabular}
\par\smallskip\noindent\parbox{\linewidth}{\footnotesize\emph{Notes.} Estimates use two-fold cross-fitting and a PLNN pilot. The first stage measures the covariate-adjusted effect of 401(k) eligibility on plan participation. IV-LATE is the ratio of the ITT estimate to the first stage. Dollar effects are in thousands of 1991 USD.}
\end{table}

\begin{figure}[!htbp]
\centering
\includegraphics[width=\linewidth]{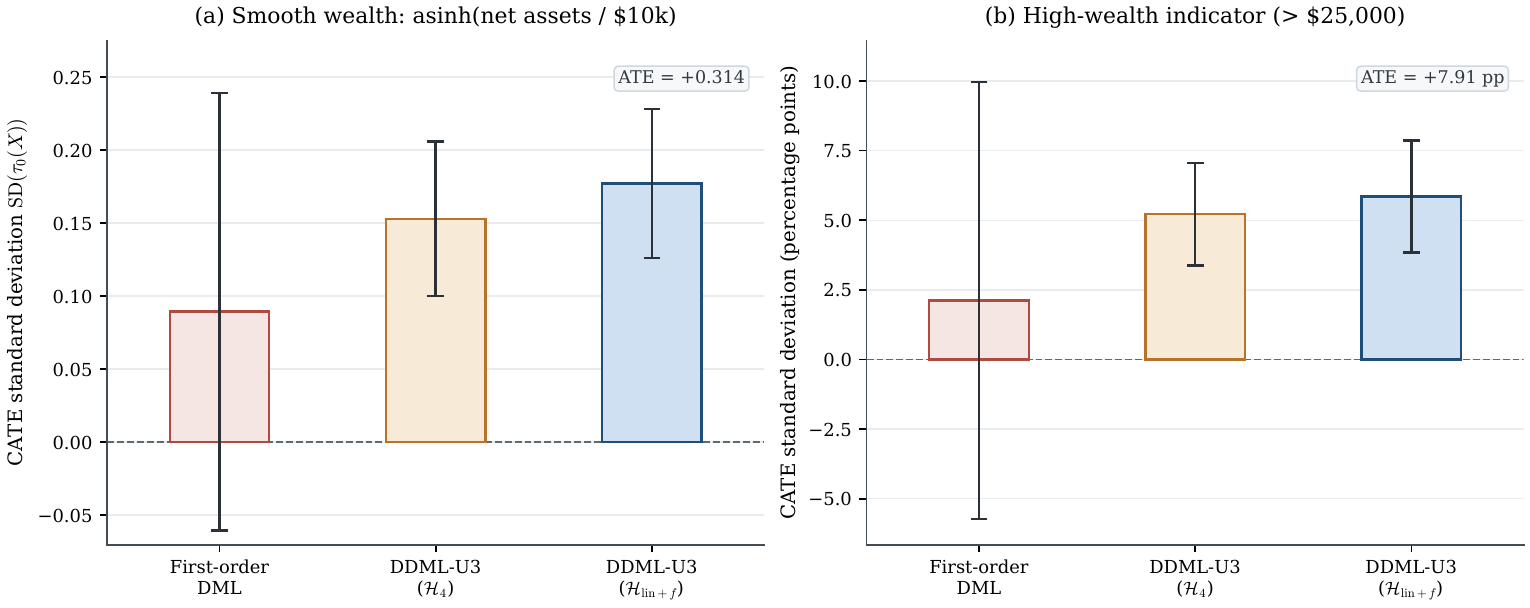}
\caption{1991 SIPP 401(k): Observed CATE standard deviation $\SD(\tau_0(X))$ under first-order DML and DDML-U3 (PLNN pilot, $n = 9{,}915$), with bars extending $\pm 1.96$ interior standard errors around each estimate (describing interior uncertainty rather than testing homogeneity).}
\label{fig:401k-reversal}
\end{figure}

Quartile averages capture heterogeneity along income alone, whereas households also differ substantially in age, pension coverage, IRA ownership, and family structure. Figure~\ref{fig:401k-reversal} and Table~\ref{tab:401k-nonlinear} turn to the full-distribution nonlinear targets and compare first-order DML with deep debiasing.

\begin{table}[!htbp]
\centering
\caption{1991 SIPP 401(k): CATE standard deviation $\SD(\tau_0)$, policy value, and take-up entropy (PLNN).}
\label{tab:401k-nonlinear}
\footnotesize\setlength{\tabcolsep}{3.5pt}
\begin{tabular}{@{}llrrrr@{}}
\toprule
Functional & Space & DML (SE) & DDML-U3 & DDML-JLOO & U3 SE \\
\midrule
\multicolumn{6}{l}{\emph{Panel A: Smooth wealth $\operatorname{asinh}(\text{net financial assets}/\$10\text{k})$ ($\mathrm{ATE} = +0.3138$, SE $0.0207$)}} \\
CATE standard deviation & $\calH_4$ & 0.0893 (0.0765) & 0.1529 & 0.1529 & 0.0271 \\
CATE standard deviation & $\calH_{\mathrm{lin}+f}$ & 0.0893 (0.0765) & 0.1771 & 0.1771 & 0.0260 \\
Smoothed policy value & $\calH_4$ & 0.2155 (0.0151) & 0.2198 & 0.2189 & 0.0152 \\
Smoothed policy value & $\calH_{\mathrm{lin}+f}$ & 0.2155 (0.0151) & 0.2229 & 0.2215 & 0.0152 \\
\midrule
\multicolumn{6}{l}{\emph{Panel B: High-wealth indicator $\ind\{\text{net financial assets} > \$25\text{k}\}$ ($\mathrm{ATE} = +7.91\text{ pp}$, SE $0.77\text{ pp}$)}} \\
CATE standard deviation (pp) & $\calH_{\mathrm{lin}+f}$ & 2.11 (4.00) & 5.85 & 5.85 & 1.03 \\
\midrule
\multicolumn{6}{l}{\emph{Panel C: Eligible take-up predictability entropy ($n_1 = 3{,}682$, $H_0 = 0.6070$ nats)}} \\
Conditional entropy & $\calH_4$ & 0.5877 (0.0071) & 0.5867 & 0.5867 & 0.0071 \\
Conditional entropy & $\calH_{\mathrm{lin}+f}$ & 0.5877 (0.0071) & 0.5859 & 0.5861 & 0.0072 \\
\bottomrule
\end{tabular}
\par\smallskip\noindent\parbox{\linewidth}{\footnotesize\emph{Notes.} The last column reports the DDML-U3 delete-one jackknife standard error. Dispersion standard errors use the interior delta method with paired fold-deletion covariance. For transformed wealth, the DML second moment is $0.1064$, whereas both DDML-U3 and DDML-JLOO in $\calH_{\mathrm{lin}+f}$ yield $0.1298$ (U3 SE $0.0174$). Entropies are in nats.}
\end{table}

Look first at Panel A of Table~\ref{tab:401k-nonlinear}, where eligibility raises transformed net financial assets by an average of $+0.3138$ (SE $0.0207$). First-order DML estimates the second moment at $0.1064$, barely above $\widehat{\mu}^2 = 0.0985$, yielding a CATE standard deviation of $0.0893$ with a standard error of $0.0765$ on the positive interior. Moving to DDML-U3 in the four-dimensional space $\calH_4$ raises the estimated CATE standard deviation to $0.1529$ (SE $0.0271$), and enriching the working space to $\calH_{\mathrm{lin}+f}$ raises it further to $0.1771$ (interior SE $0.0260$). That point estimate is nearly double the DML value and amounts to $56\%$ of the average treatment effect.

Panel B displays a similar contrast for the probability of holding more than \$25,000 in net financial assets (ATE $+7.91$ percentage points, SE $0.77$). First-order DML estimates CATE dispersion at $2.11$ percentage points with a standard error of $4.00$ percentage points on the positive interior. Deep debiasing in $\calH_{\mathrm{lin}+f}$ yields a CATE standard deviation of $5.85$ percentage points (interior SE $1.03$), nearly three times the DML estimate and equal to $74\%$ of the mean effect.

Because the delta method multiplies the variance standard error by $1/(2\widehat{s})$, these standard errors describe uncertainty at positive dispersion; under homogeneity, the variance influence function vanishes and the square root is singular at zero. To test homogeneity directly, we test the necessary implication that the treatment effect is uncorrelated with each of the nine covariates. Writing $Z_i$ for the centered and standardized covariates and $U_i$ for the cross-fitted pseudo-outcome in~\eqref{eq:sipp-pseudo}, define $v_i := Z_i(U_i - \overline{U})$, $\widehat{b} := \overline{v}$, and $\widehat{S}$ as the sample covariance of $\{v_i\}$. Under homogeneity and the conditions in Appendix~\ref{app:sipp-drift}, $W := n\widehat{b}'\widehat{S}^{-1}\widehat{b} \ad \chi^2_9$. We obtain $W = 52.44$ for the wealth indicator and $W = 52.01$ for transformed wealth, with Bonferroni-adjusted $p$-values of $7.48\times 10^{-8}$ and $8.99\times 10^{-8}$, respectively. While this test detects only heterogeneity correlated with the observed covariates, the fitted linear projections of $U$ on those covariates already have standard deviations of $5.80$ percentage points and $0.1667$, corroborating the scale of the DDML-U3 estimates.

The remaining rows of Table~\ref{tab:401k-nonlinear} confirm that deep debiasing behaves smoothly when curvature is gentler. For the smoothed policy value in Panel A, DDML-U3 raises the estimate modestly from $0.2155$ (DML) to $0.2229$ ($\calH_{\mathrm{lin}+f}$) with an unchanged standard error of $0.0152$. For eligible take-up entropy in Panel C ($n_1 = 3{,}682$, marginal entropy $H_0 = 0.6070$ nats), DDML-U3 lowers conditional entropy from $0.5877$ to $0.5859$ nats (SE $0.0072$), indicating that observed demographics explain only about $3.5\%$ of the uncertainty in whether an eligible worker enrolls. Probability clipping is nearly inactive here: $\calH_4$ clips zero of the $3{,}682$ updates, and $\calH_{\mathrm{lin}+f}$ clips only two (yielding JLOO entropy $0.5861$ nats, compared with $0.5872$ with a fourth-order continuation).

\subsection{A data-calibrated economic laboratory}\label{sec:sipp-mc}

A natural question regarding Table~\ref{tab:401k-nonlinear} is whether the larger DDML-U3 dispersion estimate for transformed wealth reflects genuine bias removal rather than finite-sample noise. To evaluate this directly in the units of the 1991 SIPP, we construct a data-calibrated simulation design. We hold the $9{,}915$ SIPP household covariate vectors, the two cross-fitted PLNN regressions for transformed wealth and the fitted take-up probabilities among eligible households fixed as the ground truth, so that the true population CATE standard deviation ($0.2398$), smoothed policy value ($0.2369$), and eligible take-up entropy ($0.5847$ nats) are known exactly in the units of Panels A and C of Table~\ref{tab:401k-nonlinear}. Across 60 replications, we redraw eligibility from its fitted propensity, generate wealth outcomes with arm-specific Gaussian disturbances matching the empirical residual scales (and Bernoulli draws for eligible take-up), and refit every pilot and debiasing estimator from scratch.

\begin{figure}[!htbp]
\centering
\includegraphics[width=0.96\linewidth]{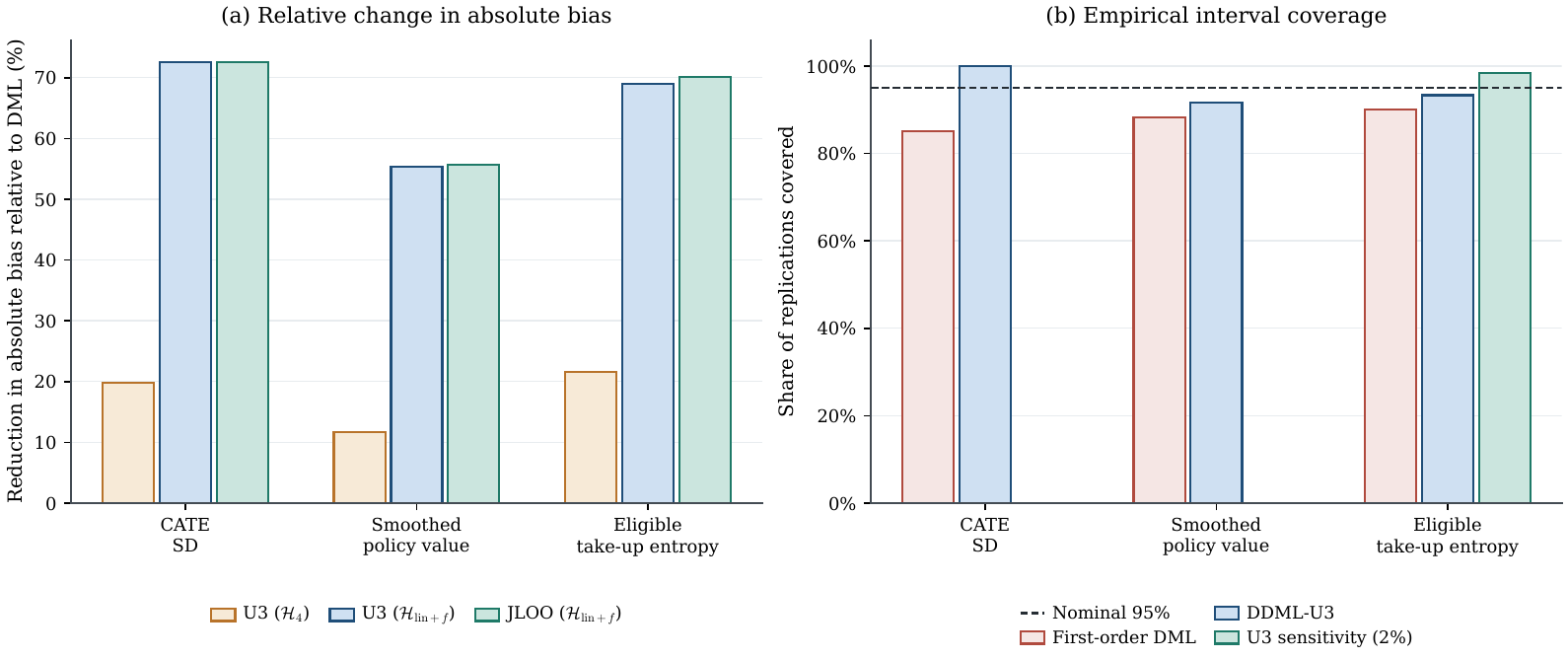}
\caption{1991 SIPP 401(k) calibrated laboratory (60 replications, PLNN, $n = 9{,}915$). (a) Relative bias reduction versus first-order DML across transformed-wealth CATE standard deviation $\SD(\tau_0(X))$, smoothed policy value, and eligible take-up entropy. (b) Empirical 95\% coverage comparing first-order DML, DDML-U3 jackknife ($\calH_{\mathrm{lin}+f}$), and, for enrollment entropy, the DDML-U3 sensitivity interval ($q_Y = 2\%$).}
\label{fig:401k-mc}
\end{figure}

\begin{table}[!htbp]
\centering
\caption{1991 SIPP 401(k) calibrated laboratory for transformed wealth and take-up: $\calH_4$ versus $\calH_{\mathrm{lin}+f}$ (60 replications, PLNN, $n = 9{,}915$).}
\label{tab:401k-mc}
\scriptsize\setlength{\tabcolsep}{2.2pt}
\begin{tabular}{@{}llrrrrrrrrr@{}}
\toprule
 & & \multicolumn{3}{c}{Bias} & \multicolumn{3}{c}{RMSE} & \multicolumn{3}{c}{95\% Coverage (\%)} \\
\cmidrule(lr){3-5}\cmidrule(lr){6-8}\cmidrule(lr){9-11}
Target ($\theta_0$) & Space & DML & U3 & JLOO & DML & U3 & JLOO & DML & U3 & U3 sens. \\
\midrule
CATE standard deviation & $\calH_4$ & $-0.0261$ & $-0.0209$ & $-0.0209$ & 0.0388 & 0.0316 & 0.0316 & 85.0 & 81.7 & --- \\
(0.2398) & $\calH_{\mathrm{lin}+f}$ & $-0.0261$ & $-0.0071$ & $-0.0071$ & 0.0388 & 0.0216 & 0.0216 & 85.0 & 100.0 & --- \\
\midrule
Smoothed policy value & $\calH_4$ & $-0.0067$ & $-0.0059$ & $-0.0059$ & 0.0148 & 0.0140 & 0.0140 & 88.3 & 90.0 & --- \\
(0.2369) & $\calH_{\mathrm{lin}+f}$ & $-0.0067$ & $-0.0030$ & $-0.0030$ & 0.0148 & 0.0130 & 0.0130 & 88.3 & 91.7 & --- \\
\midrule
Eligible take-up entropy & $\calH_4$ & $+0.0046$ & $+0.0036$ & $+0.0036$ & 0.0090 & 0.0084 & 0.0084 & 90.0 & 91.7 & 98.3 \\
(0.5847 nats) & $\calH_{\mathrm{lin}+f}$ & $+0.0046$ & $+0.0014$ & $+0.0014$ & 0.0090 & 0.0073 & 0.0073 & 90.0 & 93.3 & 98.3 \\
\bottomrule
\end{tabular}
\par\smallskip\noindent\parbox{\linewidth}{\footnotesize\emph{Notes.} Coverage is the percentage of 60 replications in which the nominal 95\% interval contains $\theta_0$. Dispersion standard errors use the positive-interior delta method. Enrollment entropy sensitivity intervals use the lower-endpoint expansion in Appendix~\ref{app:sensitivity} with $q_Y = 2\%$. Because the nuisance-product drift in Appendix~\ref{app:sipp-drift} has no finite-sample budget in this experiment, sensitivity intervals are omitted (---) for the two-arm wealth targets.}
\end{table}

Figure~\ref{fig:401k-mc} and Table~\ref{tab:401k-mc} summarize the calibrated simulation results. On transformed-wealth CATE standard deviation, first-order DML is biased downward by $-0.0261$ (nearly $11\%$ of the true dispersion), producing an RMSE of $0.0388$ and empirical coverage of $85.0\%$ (51 of 60 draws). Enriched DDML-U3 (with the same point estimates as DDML-JLOO) reduces that bias by $73\%$ to $-0.0071$, lowers RMSE by $44\%$ to $0.0216$, and covers the true dispersion in all 60 replications ($100.0\%$). Notice also why the enriched space $\calH_{\mathrm{lin}+f}$ matters: the four-dimensional space $\calH_4$ removes only $20\%$ of DML's bias ($-0.0209$), whereas adding the bounded SIPP covariate coordinates captures more of the variation in $\tau_0(X)$. Similar improvements appear for smoothed policy value (bias cut by $55\%$, coverage rising from $88.3\%$ to $91.7\%$) and eligible take-up entropy (bias cut by $69\%$, coverage rising from $90.0\%$ to $93.3\%$ for the U3 jackknife and $98.3\%$ under the $2\%$ sensitivity budget). Probability clipping affects fewer than $0.1\%$ of simulated entropy updates (8 in $\calH_4$ and 219 in $\calH_{\mathrm{lin}+f}$ out of $220{,}920$), and using a fourth-order continuation in $\calH_{\mathrm{lin}+f}$ yields nearly identical JLOO bias ($+0.0015$) and RMSE ($0.0071$).

\section{Proxy-Means Poverty Targeting in the 1995 UK FES}\label{sec:ukfes}

When total household expenditure is difficult to verify, social assistance programs often rely on easily observed consumption shares, such as food and fuel, to target anti-poverty transfers. We study this proxy-means targeting problem in the 1995 UK Family Expenditure Survey (FES). Quantifying how much information consumption shares contain about poverty requires estimating conditional Shannon entropy $\E[H(g_0(X))]$, whose second derivative $-1/\{p(1-p)\}$ steepens rapidly as predicted poverty probabilities approach $0$ or $1$.

Unlike the larger SIPP application in Section~\ref{sec:sipp} ($n = 9{,}915$), the UK FES sample is moderate ($n = 1{,}655$, with $314$ observations per fold in the childless group) and many households have poverty probabilities near zero. This setting highlights a practical finite-sample trade-off: when covariates become richer and probabilities approach $0$ or $1$, third-order Taylor expansions around a biased pilot can lose precision, whereas evaluating the score at the leave-one-out updated fit via stabilized DDML-JLOO reduces calibrated RMSE by $40\%$ to $55\%$ for the full-basket entropy levels.

\subsection{Data and sample overview}\label{sec:uk-data}

We use the 1995 UK FES sample of \citet{bck2007}, comprising $n = 1{,}655$ married or cohabiting couples with an employed household head: $628$ childless couples and $1{,}027$ couples with children. We study two low-expenditure indicators: expenditure in the bottom sample quintile ($20.0\%$ overall, $25.0\%$ without children and $16.9\%$ with children) and expenditure below $60\%$ of the sample median ($11.2\%$ overall, $15.9\%$ without children and $8.4\%$ with children). Table~\ref{tab:uk-summary} summarizes the seven budget shares, total expenditure, and head earnings.

\begin{table}[!htbp]
\centering
\caption{1995 UK FES sample summary statistics ($n = 1{,}655$ working couples).}
\label{tab:uk-summary}
\footnotesize\setlength{\tabcolsep}{4.5pt}
\begin{tabular}{@{}lrrrr@{}}
\toprule
Variable & Full mean & Std.\ dev. & No kids ($628$) & With kids ($1{,}027$) \\
\midrule
Food share (\%) & 20.74 & 9.71 & 17.76 & 22.56 \\
Fuel share (\%) & 6.51 & 3.73 & 6.12 & 6.75 \\
Leisure share (\%) & 12.97 & 13.43 & 13.57 & 12.61 \\
Motor share (\%) & 13.86 & 9.11 & 14.88 & 13.24 \\
Alcohol share (\%) & 5.78 & 6.24 & 7.12 & 4.96 \\
Catering share (\%) & 8.05 & 5.69 & 8.29 & 7.90 \\
Fares share (\%) & 1.67 & 4.41 & 2.16 & 1.37 \\
\midrule
Log total expenditure & 5.422 & 0.449 & 5.374 & 5.450 \\
Log head earnings & 5.858 & 0.538 & 5.771 & 5.911 \\
Bottom-20\% expenditure poverty (\%) & 20.0 & --- & 25.0 & 16.9 \\
UK 60\%-of-median poverty (\%) & 11.2 & --- & 15.9 & 8.4 \\
\bottomrule
\end{tabular}
\par\smallskip\noindent\parbox{\linewidth}{\footnotesize\emph{Notes.} Moments refer to working couples in the 1995 UK FES sample of \citet{bck2007}. Budget shares and low-expenditure rates are expressed as percentages.}
\end{table}

\subsection{Information value of budget shares for predicting poverty}\label{sec:uk-info}

Let $Y$ indicate expenditure below the chosen poverty line and let $g_0(X) := \Pr(Y = 1 \mid X)$ be its conditional probability given a set of budget shares $X$. The mutual information $I(Y; X) := H(\E[Y]) - \E[H(g_0(X))]$, evaluated empirically as a percentage of the sample marginal entropy $H_0 := H(\bar{Y})$, measures the share of total poverty uncertainty resolved by observing $X$ (an entropy analog of $R^2$ for binary poverty status, ranging from $0\%$ for no predictive power to $100\%$ for perfect prediction). Because $H(p)$ is strictly concave, first-order DML overestimates conditional entropy and therefore systematically \emph{understates} targeting power.

\begin{figure}[!htbp]
\centering
\includegraphics[width=0.96\linewidth]{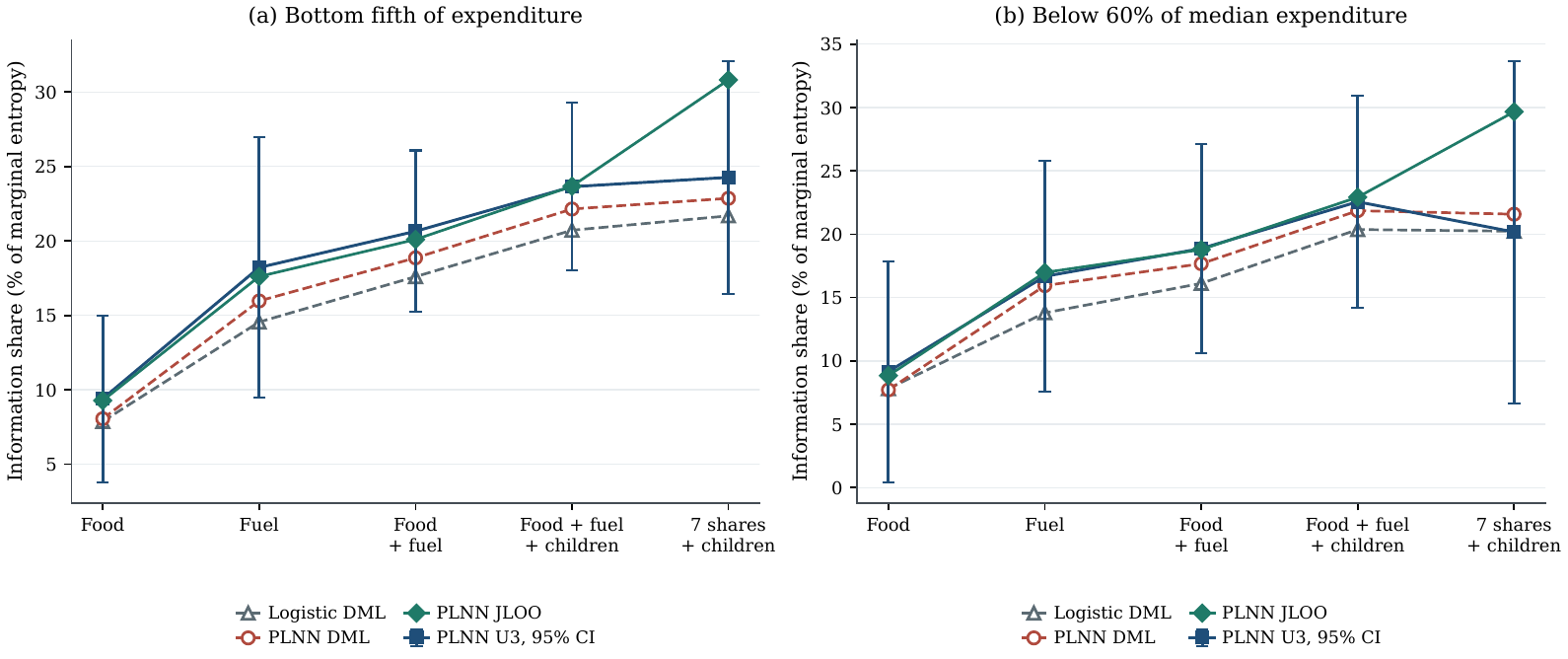}
\caption{Information about low household expenditure as a percentage of empirical entropy $H_0$ under $\calH_{\mathrm{lin}+f}$. Curves show logistic DML, PLNN DML, DDML-U3, and stabilized DDML-JLOO. Whiskers show 95\% intervals ($\pm z_{0.975}$ U3 delete-one standard errors), holding the sample expenditure threshold and $H_0$ fixed.}
\label{fig:uk-poverty}
\end{figure}

Figure~\ref{fig:uk-poverty} and Table~\ref{tab:uk-poverty} trace how predictive information grows across five predictor sets in the enriched working space $\calH_{\mathrm{lin}+f}$. For the bottom expenditure quintile (Panel A, $H_0 = 0.5004$ nats), food share alone resolves $9.4\%$ of poverty uncertainty under PLNN DDML-U3, while fuel share alone is nearly twice as informative at $18.2\%$. Combining food and fuel shares raises the information value to $20.6\%$ under U3 ($20.1\%$ under JLOO), compared with $18.9\%$ under first-order DML. Adding an indicator for children brings the estimate to $23.6\%$ under U3 and $23.7\%$ under JLOO.

\begin{table}[!htbp]
\centering
\caption{1995 UK FES: Poverty information value from household budget shares ($\calH_{\mathrm{lin}+f}$).}
\label{tab:uk-poverty}
\footnotesize\setlength{\tabcolsep}{2.8pt}
\begin{tabular}{@{}llrrrrrrr@{}}
\toprule
 & & \multicolumn{3}{c}{Cond.\ entropy (nats)} & & \multicolumn{3}{c}{Info.\ value (\% of $H_0$)} \\
\cmidrule(lr){3-5}\cmidrule(lr){7-9}
Predictor set & Learner & DML & U3 & JLOO & U3 SE & DML & U3 & JLOO \\
\midrule
\multicolumn{9}{l}{\emph{Panel A: Bottom-20\% expenditure poverty ($H_0 = 0.5004$ nats)}} \\
Food share & PLNN & 0.4601 & 0.4533 & 0.4540 & 0.0143 & 8.1 & 9.4 & 9.3 \\
Fuel share & PLNN & 0.4205 & 0.4093 & 0.4123 & 0.0223 & 16.0 & 18.2 & 17.6 \\
Food + Fuel & Logistic & 0.4123 & 0.3930 & 0.3988 & 0.0151 & 17.6 & 21.5 & 20.3 \\
Food + Fuel & PLNN & 0.4060 & 0.3971 & 0.3998 & 0.0139 & 18.9 & 20.6 & 20.1 \\
Food + Fuel + Kids & PLNN & 0.3896 & 0.3821 & 0.3819 & 0.0144 & 22.1 & 23.6 & 23.7 \\
All 7 shares + Kids & Logistic & 0.3919 & 0.3812 & 0.3475 & 0.0192 & 21.7 & 23.8 & 30.5 \\
All 7 shares + Kids & PLNN & 0.3860 & 0.3790 & 0.3462 & 0.0200 & 22.9 & 24.3 & 30.8 \\
\midrule
\multicolumn{9}{l}{\emph{Panel B: UK 60\%-of-median expenditure poverty ($11.2\%$ rate, $H_0 = 0.3515$ nats)}} \\
Food share & PLNN & 0.3244 & 0.3193 & 0.3204 & 0.0156 & 7.7 & 9.2 & 8.8 \\
Fuel share & PLNN & 0.2954 & 0.2929 & 0.2918 & 0.0163 & 15.9 & 16.7 & 17.0 \\
Food + Fuel & PLNN & 0.2894 & 0.2852 & 0.2855 & 0.0148 & 17.7 & 18.9 & 18.8 \\
Food + Fuel + Kids & PLNN & 0.2747 & 0.2722 & 0.2709 & 0.0150 & 21.9 & 22.6 & 22.9 \\
All 7 shares + Kids & Logistic & 0.2804 & 0.2864 & 0.2495 & 0.0263 & 20.2 & 18.5 & 29.0 \\
All 7 shares + Kids & PLNN & 0.2756 & 0.2806 & 0.2472 & 0.0242 & 21.6 & 20.2 & 29.7 \\
\bottomrule
\end{tabular}
\par\smallskip\noindent\parbox{\linewidth}{\footnotesize\emph{Notes.} Two-fold cross-fitted estimates use $\calH_{\mathrm{lin}+f}$. Information percentage is $100(H_0 - \thh)/H_0$. U3 jackknife SEs hold the sample expenditure threshold fixed. JLOO clips leave-one-out probability updates to $[0.02, 0.98]$.}
\end{table}

Once all seven budget shares and children status enter the model, the choice of debiasing estimator becomes decisive. For bottom-20\% poverty, first-order DML attributes $22.9\%$ of entropy to the full basket, DDML-U3 attributes $24.3\%$, and stabilized DDML-JLOO attributes $30.8\%$ (closely matched by the logistic pilot at $30.5\%$). For the stricter 60\%-of-median poverty line (Panel B), the divergence is even clearer: DML estimates $21.6\%$, DDML-U3 actually slips to $20.2\%$, whereas stabilized DDML-JLOO estimates $29.7\%$. With eight predictors, many fitted probabilities are near zero, where entropy derivatives grow large, and $23.7\%$ ($392$ of $1{,}655$) of bottom-quintile JLOO updates touch the $[0.02, 0.98]$ boundary. Before clipping, $330$ updates ($19.9\%$) lie outside $(0,1)$.

\subsection{Standardized contrasts between couples with and without children}\label{sec:uk-kids}

We next standardize consumption allocations and poverty predictability for couples with and without children to a common distribution of controls (log expenditure and log head earnings for budget shares, and budget shares for poverty entropy). Interpreting these standardized contrasts causally requires conditional exchangeability, consistency, and overlap. Here they summarize differences across working couples with comparable observables.

\begin{figure}[!htbp]
\centering
\includegraphics[width=0.96\linewidth]{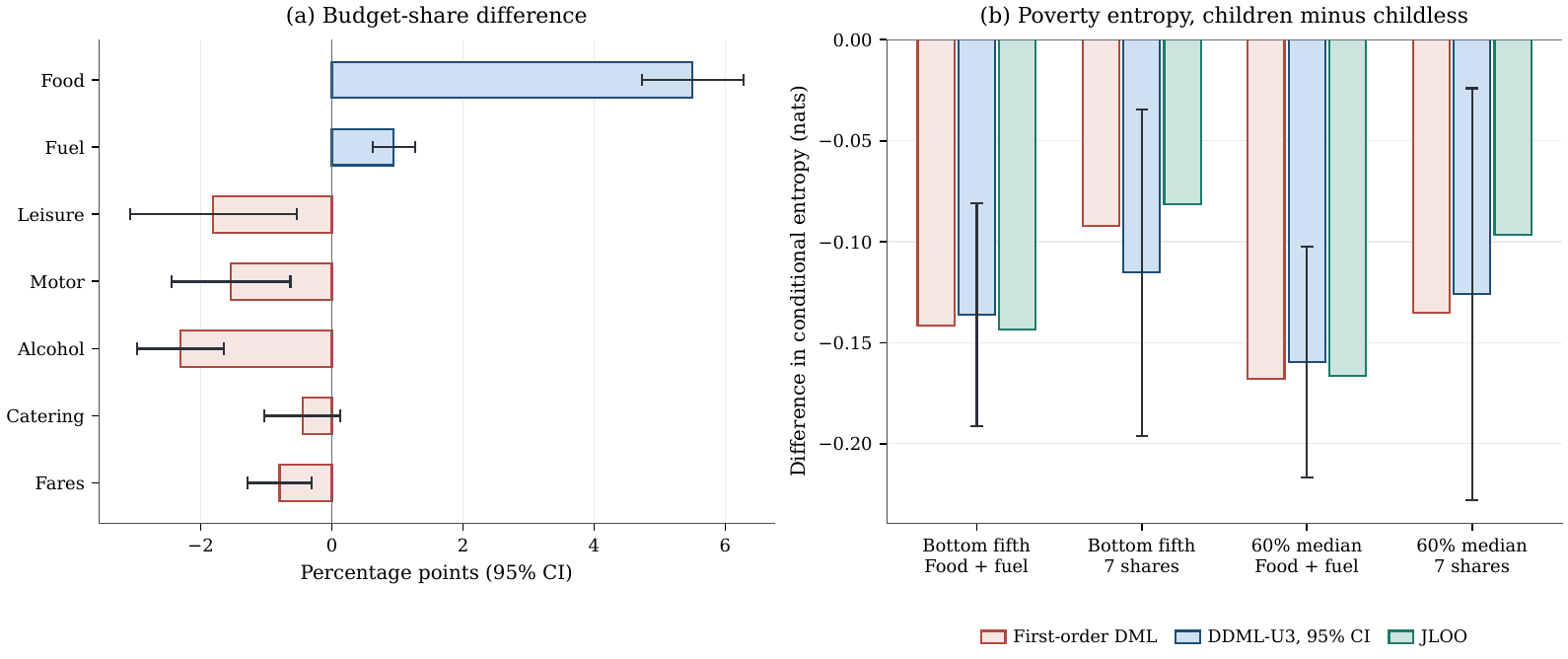}
\caption{Standardized differences between couples with and without children under PLNN and $\calH_{\mathrm{lin}+f}$. (a) Budget-share differences at common expenditure and earnings with 95\% intervals. (b) Differences in poverty entropy at common budget shares, using paired household deletions for U3 intervals.}
\label{fig:uk-kids}
\end{figure}

\begin{table}[!htbp]
\centering
\caption{Standardized budget shares and predictable dispersion by children status in the 1995 UK FES.}
\label{tab:uk-cf-shares}
\footnotesize\setlength{\tabcolsep}{5pt}
\begin{tabular}{@{}lrrrrrr@{}}
\toprule
 & \multicolumn{2}{c}{Counterfactual mean (\%)} & \multicolumn{2}{c}{Difference (pp)} & \multicolumn{2}{c}{Predictable $\SD(g_0)$ (pp)} \\
\cmidrule(lr){2-3}\cmidrule(lr){4-5}\cmidrule(lr){6-7}
Good & No kids & With kids & Estimate & SE & No kids & With kids \\
\midrule
Food & 17.22 & 22.72 & $+5.50$ & 0.40 & 5.48 & 4.67 \\
Fuel & 5.93 & 6.88 & $+0.95$ & 0.17 & 2.00 & 2.00 \\
Leisure & 14.21 & 12.40 & $-1.81$ & 0.65 & 6.22 & 5.73 \\
Motor & 14.81 & 13.27 & $-1.54$ & 0.46 & 3.06 & 1.99 \\
Alcohol & 7.25 & 4.94 & $-2.31$ & 0.34 & 1.22 & 0.62 \\
Catering & 8.31 & 7.86 & $-0.45$ & 0.30 & 1.92 & 0.00$^{\dagger}$ \\
Fares & 2.18 & 1.38 & $-0.80$ & 0.25 & 0.40 & 0.35 \\
\bottomrule
\end{tabular}
\par\smallskip\noindent\parbox{\linewidth}{\footnotesize\emph{Notes.} Each arm averages over the common distribution of log expenditure and log head earnings. Mean differences use paired AIPW scores. Predictable dispersion uses DDML-U3 for $\E[g_0(d, Z)^2]$ minus the squared arm mean. $^{\dagger}$For catering, predictable $\SD(g_0)$ is $1.92$ pp for childless couples and truncated to $0.00$ for couples with children due to a slightly negative estimated variance.}
\end{table}

\begin{table}[!htbp]
\centering
\caption{1995 UK FES: Counterfactual poverty entropy $\E[H(g_0(d, Z))]$ by presence of children (nats).}
\label{tab:uk-cf-pov}
\footnotesize\setlength{\tabcolsep}{2.8pt}
\begin{tabular}{@{}llrrrrrr@{}}
\toprule
 & & \multicolumn{2}{c}{Arm level (DDML-U3)} & \multicolumn{3}{c}{Counterfactual diff.\ $\Delta$} & U3 \\
\cmidrule(lr){3-4}\cmidrule(lr){5-7}
Poverty line (Controls $Z$) & Learner & No kids & With kids & DML & U3 & JLOO & SE \\
\midrule
Bottom-20\% (Food, Fuel) & Logistic & 0.4875 & 0.3423 & $-0.1378$ & $-0.1452$ & $-0.1504$ & 0.0282 \\
Bottom-20\% (Food, Fuel) & PLNN & 0.4845 & 0.3483 & $-0.1414$ & $-0.1362$ & $-0.1436$ & 0.0282 \\
Bottom-20\% (All 7 shares) & Logistic & 0.4731 & 0.3658 & $-0.0860$ & $-0.1074$ & $-0.0825$ & 0.0490 \\
Bottom-20\% (All 7 shares) & PLNN & 0.4727 & 0.3575 & $-0.0920$ & $-0.1152$ & $-0.0816$ & 0.0413 \\
\midrule
60\%-Median (Food, Fuel) & Logistic & 0.3892 & 0.2215 & $-0.1623$ & $-0.1678$ & $-0.1631$ & 0.0315 \\
60\%-Median (Food, Fuel) & PLNN & 0.3844 & 0.2247 & $-0.1677$ & $-0.1597$ & $-0.1663$ & 0.0292 \\
60\%-Median (All 7 shares) & Logistic & 0.3890 & 0.2469 & $-0.1312$ & $-0.1421$ & $-0.0891$ & 0.0590 \\
60\%-Median (All 7 shares) & PLNN & 0.3667 & 0.2407 & $-0.1351$ & $-0.1260$ & $-0.0967$ & 0.0520 \\
\bottomrule
\end{tabular}
\par\smallskip\noindent\parbox{\linewidth}{\footnotesize\emph{Notes.} Each arm uses the training Gram matrix $|\calT_{-\ell}|^{-1}\sum_{i\in\calT_{-\ell}}\ind\{D_i=d\}b_i b_i'$ with ridge $0.010$ in $\calH_{\mathrm{lin}+f}$. Propensities are clipped to $[0.08, 0.92]$. U3 jackknife SEs delete the same household from both arms while holding the sample poverty threshold fixed. JLOO uses stabilized updates. In the seven-share rows, the divergence from U3 may reflect boundary curvature in the smaller childless arm ($n_a \simeq 314$ per fold, analyzed in Section~\ref{sec:uk-mc}).}
\end{table}

Figure~\ref{fig:uk-kids} and Table~\ref{tab:uk-cf-shares} show that at common total expenditure and earnings, couples with children allocate $5.50$ percentage points more of their budget to food (SE $0.40$) and $0.95$ percentage points more to fuel (SE $0.17$), offset by lower shares on alcohol ($-2.31$ pp, SE $0.34$), leisure ($-1.81$ pp, SE $0.65$), and motoring ($-1.54$ pp, SE $0.46$). A partially linear IV robustness check instrumenting log expenditure with log head earnings ($F = 362.9$, reported in Appendix~\ref{app:uk-pliv}) shifts the food Engel slope from $-0.1080$ to $-0.0809$ while leaving the children food-share effect nearly unchanged at $+5.42$ percentage points (SE $0.41$), suggesting limited sensitivity to this choice of instrument. For bottom-quintile poverty standardized on food and fuel shares (Table~\ref{tab:uk-cf-pov}), conditional entropy is substantially lower for couples with children ($0.3483$ nats) than for childless couples ($0.4845$ nats), a gap of $-0.1362$ nats (SE $0.0282$), indicating that poverty status is markedly less uncertain (more predictable from food and fuel shares) among couples with children.

\subsection{Calibrated laboratory: \texorpdfstring{entropy estimation near probability boundaries}{entropy estimation near probability boundaries}}\label{sec:uk-mc}

To compare the estimators in Table~\ref{tab:uk-poverty}, where stabilized JLOO estimates $30.8\%$ information for seven shares and the indicator for children versus $24.3\%$ for DDML-U3, we run 100 paired Bernoulli simulations calibrated to the UK FES covariates and fitted poverty probabilities. Within each replication, $\calH_4$ and $\calH_{\mathrm{lin}+f}$ share identical outcomes, folds, pilots, and learned residual directions (using the small ridge penalties noted in Section~\ref{sec:working-space}).

\begin{figure}[!htbp]
\centering
\includegraphics[width=0.96\linewidth]{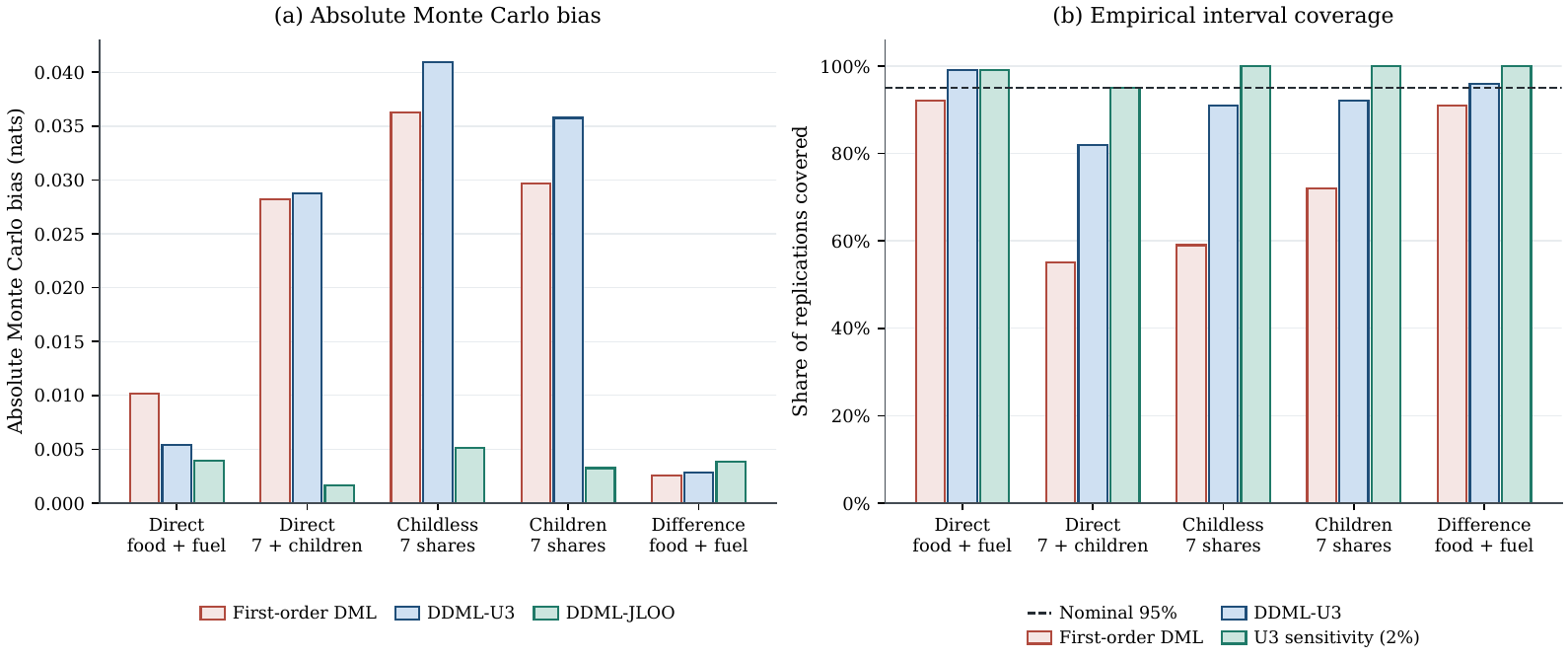}
\caption{Absolute bias and 95\% interval coverage for five UK FES targets across 100 paired simulations in $\calH_{\mathrm{lin}+f}$. Sensitivity intervals use $q_Y = 2\%$ and, for arm targets, $q_\alpha = 2\%$. The sensitivity interval for the food-and-fuel contrast covers the target in all 100 draws.}
\label{fig:uk-mc}
\end{figure}

\begin{table}[!htbp]
\centering
\caption{1995 UK FES calibrated laboratory: simple $\calH_4$ versus enriched $\calH_{\mathrm{lin}+f}$ (100 replications, PLNN).}
\label{tab:uk-mc}
\scriptsize\setlength{\tabcolsep}{1.8pt}
\begin{tabular}{@{}llrrrrrrrrr@{}}
\toprule
 & & \multicolumn{3}{c}{Bias} & \multicolumn{3}{c}{RMSE} & \multicolumn{3}{c}{95\% Coverage (\%)} \\
\cmidrule(lr){3-5}\cmidrule(lr){6-8}\cmidrule(lr){9-11}
Target ($\theta_0$) & Space & DML & U3 & JLOO & DML & U3 & JLOO & DML & U3 & U3 sens. \\
\midrule
Direct: Food + Fuel & $\calH_4$ & $+0.0102$ & $+0.0066$ & $+0.0050$ & 0.0174 & 0.0150 & 0.0148 & 92.0 & 98.0 & 100.0 \\
(0.39970) & $\calH_{\mathrm{lin}+f}$ & $+0.0102$ & $+0.0054$ & $+0.0039$ & 0.0174 & 0.0146 & 0.0144 & 92.0 & 99.0 & 99.0 \\
\midrule
Direct: All 7 + Kids & $\calH_4$ & $+0.0282$ & $+0.0261$ & $+0.0106$ & 0.0315 & 0.0298 & 0.0181 & 55.0 & 78.0 & 94.0 \\
(0.36667) & $\calH_{\mathrm{lin}+f}$ & $+0.0282$ & $+0.0287$ & $+0.0016$ & 0.0315 & 0.0335 & 0.0142 & 55.0 & 82.0 & 95.0 \\
\midrule
CF No Kids: All 7 & $\calH_4$ & $+0.0362$ & $+0.0341$ & $+0.0154$ & 0.0434 & 0.0433 & 0.0293 & 59.0 & 79.0 & 100.0 \\
(0.42838, $n_a \simeq 314$) & $\calH_{\mathrm{lin}+f}$ & $+0.0362$ & $+0.0410$ & $-0.0051$ & 0.0434 & 0.0531 & 0.0260 & 59.0 & 91.0 & 100.0 \\
\midrule
CF Kids: All 7 & $\calH_4$ & $+0.0297$ & $+0.0324$ & $+0.0186$ & 0.0370 & 0.0409 & 0.0277 & 72.0 & 80.0 & 100.0 \\
(0.33849, $n_a \simeq 514$) & $\calH_{\mathrm{lin}+f}$ & $+0.0297$ & $+0.0358$ & $+0.0032$ & 0.0370 & 0.0478 & 0.0207 & 72.0 & 92.0 & 100.0 \\
\midrule
CF Diff $\Delta$: Food + Fuel & $\calH_4$ & $-0.0026$ & $+0.0035$ & $+0.0044$ & 0.0342 & 0.0332 & 0.0334 & 91.0 & 94.0 & 100.0 \\
($-0.12935$) & $\calH_{\mathrm{lin}+f}$ & $-0.0026$ & $+0.0029$ & $+0.0038$ & 0.0342 & 0.0337 & 0.0339 & 91.0 & 96.0 & 100.0 \\
\bottomrule
\end{tabular}
\par\smallskip\noindent\parbox{\linewidth}{\footnotesize\emph{Notes.} Paired simulations across 100 draws. Coverage is the percentage of nominal 95\% intervals containing $\theta_0$. U3 sens.\ uses $q_Y = q_\alpha = 2\%$ (only $q_Y$ enters direct intervals, with exact radii in Appendix~\ref{app:uk-sens}). Arm sizes $n_a$ per fold are approximate.}
\end{table}

Figure~\ref{fig:uk-mc} and Table~\ref{tab:uk-mc} clarify the empirical discrepancy. When predicting poverty from two shares (Food + Fuel), both U3 and JLOO perform well, reducing bias by $47\%$--$62\%$ and RMSE by $16\%$--$17\%$ with $99.0\%$ U3 coverage. Once all seven shares enter, however, first-order DML exhibits large upward bias ($+0.0282$ direct, $+0.0362$ childless arm) and its coverage falls to $55.0\%$ and $59.0\%$, respectively. When predicted probabilities crowd near $0$ or $1$ with seven shares, DDML-U3 does not improve point accuracy in $\calH_{\mathrm{lin}+f}$ (RMSE rises from $0.0315$ to $0.0335$ direct and from $0.0434$ to $0.0531$ in the smaller childless arm, with empirical sensitivity-interval coverage of $95.0\%$--$100.0\%$). Stabilized DDML-JLOO, by contrast, removes $86\%$--$94\%$ of DML's bias and reduces RMSE by $55\%$ direct ($0.0315$ to $0.0142$), $40\%$ in the childless arm ($0.0434$ to $0.0260$), and $44\%$ in the with-children arm ($0.0370$ to $0.0207$). Across the 100 draws, $18.0\%$ of direct full-basket updates ($13.4\%$ childless, $19.7\%$ with children) hit the $[0.02, 0.98]$ boundary, confirming that clipping is an integral part of JLOO's finite-sample stabilization when many probabilities lie near $0$ or $1$. Because arm-level biases can partially cancel in a difference, the seven-share contrast in Table~\ref{tab:headline-summary} exhibits higher RMSE than DML ($+45\%$ for U3 and $+7\%$ for JLOO).

To check sensitivity to clipping in the direct seven-share specification with children, we hold the leaves and their variance estimate fixed while clipping updates to $[c, 1 - c]$. Across $c \in \{0.01, 0.02, 0.03, 0.05\}$, estimated entropy moves modestly from $0.3402$ to $0.3534$ nats ($0.3462$ at $c = 0.02$), with calibrated RMSE tightly clustered between $0.0140$ and $0.0147$ ($0.0142$ at $c = 0.02$); omitting the Jensen correction at $c = 0.02$ raises the estimate to $0.3609$ nats and RMSE to $0.0205$. Given the active clipping, we treat stabilized JLOO here as a point estimator.

\section{Gasoline Tax Welfare in the 2001 US NHTS}\label{sec:usgas}

Following \citet{bhp2012}, we next examine the welfare cost and distributional incidence of a 20\% gasoline tax (raising the retail price from \$1.33 to \$1.596 per gallon) using $n = 4{,}812$ households in the 2001 National Household Travel Survey (NHTS), who consumed an average of $1{,}584$ gallons per year at an average retail price of \$1.329 per gallon (SD \$0.076).

This application serves two roles in the guide. First, it illustrates how instrumental-variables variation disciplines structural welfare measures, including exact \citet{hausman1981} equivalent and compensating variations and Harberger deadweight loss, when price sensitivity varies with income. Second, it provides a low-curvature benchmark: on smooth exponential demand welfare at $n = 4{,}812$, first-order DML is already within 51 cents of DDML-U3, showing that higher-order debiasing remains stable when nuisance bias is small, while still yielding substantial bias reductions on residual variance ($-82\%$) and heavy-driver targeting entropy ($-53\%$ to $-87\%$).

\subsection{Identification and reduced-form-to-structural welfare bridge}\label{sec:us-setup}

For annual gallons $Q$, observed retail price $P$, and household income $y$, write $\tilde{y} := \log y - \overline{\log y}$. We allow the price elasticity to vary with log income in the partially linear instrumental-variables (PLIV) demand model
\begin{equation}\label{eq:pliv}
 \log Q = \beta(y)\log P + h_0(X) + U, \qquad
 \beta(y) = \beta_0 + \beta_1 \tilde{y}, \qquad \E[U \mid Z_{\rm oil}, X] = 0,
\end{equation}
where $X$ contains 17 controls for log income, household and driver demographics, transit access, urbanicity, and population density. Following \citet{bhp2012}, we instrument retail price using distance from the Gulf Coast refining hub $Z_{\rm oil}$, a supply-cost shifter residualized on $X$ via two-fold cross-fitting along with its interaction with $\tilde{y}$.

At the structural price slope, the adjusted outcome $Y^* := \log Q - \beta(y)\log P$ satisfies $\E[Y^* \mid X] = h_0(X)$. Evaluating the tax at fixed policy prices $p_\star = \$1.33$ and $p_1 = (1 + \tau)p_\star = \$1.596$ ($\tau = 0.20$) removes any covariance between observed endogenous prices and the demand disturbance $U$. Under a homoskedastic Gaussian working model for $U \mid X$, $\E[e^U \mid X] = c := \exp(\sigma_U^2 / 2)$ ($c = 1.194$ in the income-varying PLIV fit, versus an empirical mean exponentiated residual of $1.183$), yielding standardized demand $q(p, X) := c\, p^{\beta(y)} e^{h_0(X)}$. Integrating from $p_\star$ to $p_1$ gives Marshallian consumer surplus loss $C$, post-tax revenue $R$, and Marshallian excess burden $C - R$:
\[
 C = c\,p_\star^{1+\beta(y)} e^{h_0(X)} \frac{(1+\tau)^{1+\beta(y)} - 1}{1+\beta(y)}, \qquad
 R = (p_1 - p_\star) q(p_1, X).
\]
To form local \citet{hausman1981} equivalent and compensating variations, we specify an auxiliary income response $q_{\rm aux}(p, e; X) = q(p, X)(e/y)^{\eta_\star}$ with partially linear income elasticity $\widehat{\eta}_\star = 0.309$ and integrate $de/dp = q_{\rm aux}(p, e; X)$, obtaining $\mathrm{EV}_{\rm aux} = y[1 - \{1 - (1 - \eta_\star)\rho\}^{1/(1 - \eta_\star)}]$ and $\mathrm{CV}_{\rm aux} = y[\{1 + (1 - \eta_\star)\rho\}^{1/(1 - \eta_\star)} - 1]$ where $\rho := C / y$. Holding the structural slopes fixed, $C$ is proportional to $\exp(h_0)$ and $\partial^2 \mathrm{EV}_{\rm aux}/\partial h_0^2 = C\{1 - (1 - \eta_\star)\rho\}^{(2\eta_\star - 1)/(1 - \eta_\star)}(1 - \rho)$, so $\mathrm{EV}_{\rm aux}$ is locally convex for $\rho < 1$ on the domain of the formula. We apply Algorithms~\ref{alg:ddml-u3} and~\ref{alg:ddml-jloo} directly to $Y^*$ (holding the estimated structural slopes fixed in the working standard errors). Alongside welfare, we estimate the disturbance variance $\sigma_U^2 = \E[(Y^*)^2 - h_0(X)^2]$ and the conditional Shannon entropy of being a heavy driver ($Q > 2{,}000$ gallons per year, $24.5\%$ of households, $H_0 = 0.5570$ nats).

\subsection{Specification comparisons, welfare, and household incidence}\label{sec:us-results}

\begin{figure}[!htbp]
\centering
\includegraphics[width=0.96\linewidth]{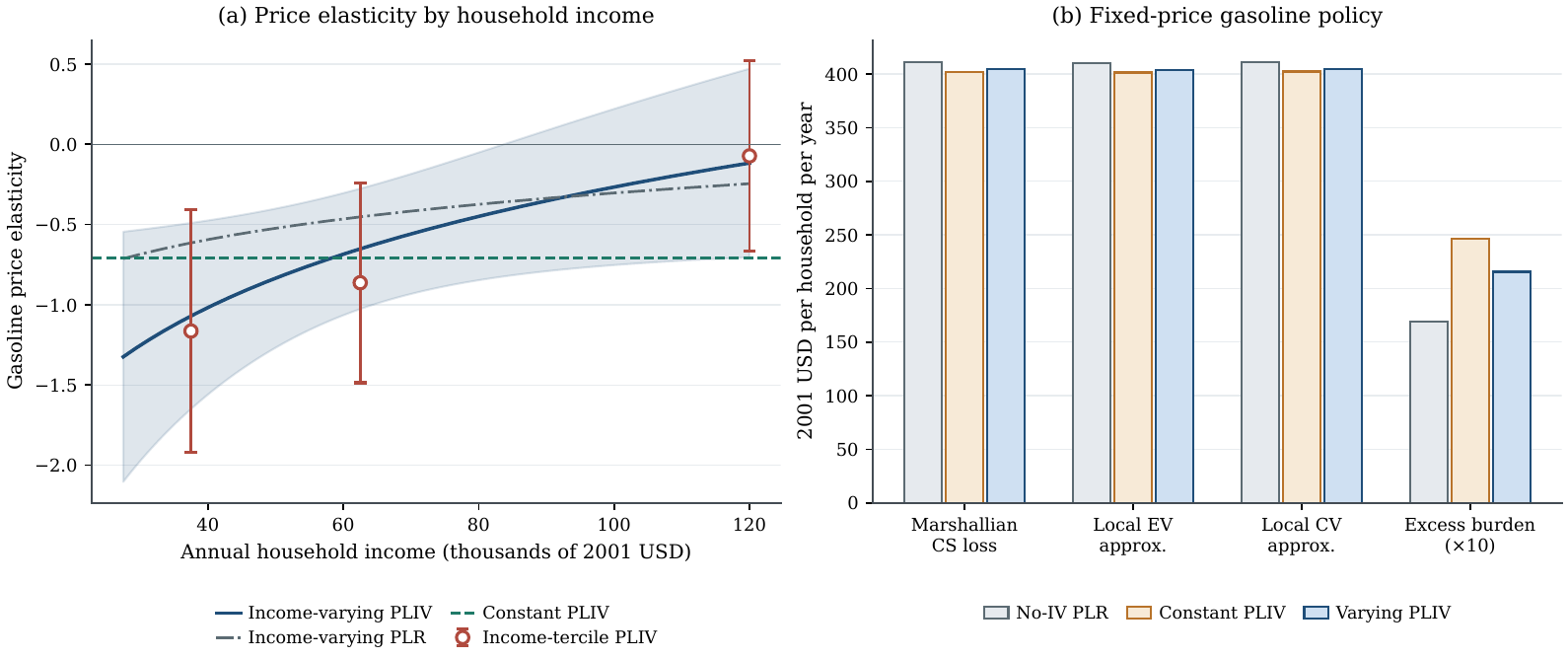}
\caption{2001 US gasoline demand and a 20\% price increase from \$1.33 to \$1.596 per gallon ($n = 4{,}812$). (a) Income-dependent PLIV price elasticity with pointwise 95\% confidence band across income, income-tercile IV estimates, and constant-slope and no-instrument partially linear regression (PLR) benchmarks. (b) Point estimates of annual consumer surplus loss, local EV and CV, and Marshallian excess burden ($\times 10$) in 2001 dollars per household (standard errors appear in Table~\ref{tab:us-pliv}).}
\label{fig:us-welfare}
\end{figure}

Figure~\ref{fig:us-welfare} and Table~\ref{tab:us-pliv} walk through the competing demand specifications. The Gulf Coast distance instrument is very strong ($F_{\rm base} = 7{,}023.5$, $F_{\rm int} = 1{,}693.6$ under PLNN). Instrumenting price moves the constant elasticity sharply from No-IV to $-0.708$ (SE $0.197$), and allowing income heterogeneity yields $\widehat{\beta}_0 = -0.715$ (SE $0.198$) and $\widehat{\beta}_1 = +0.820$ (SE $0.395$): lower-income households are substantially more price-elastic than affluent households. (Adding a quadratic log-income interaction gives $-0.052$, SE $0.358$, supporting the linear interaction.)

\begin{table}[!htbp]
\centering
\caption{2001 US NHTS: Gasoline price elasticities and welfare at the common policy prices (\$1.33 to \$1.596).}
\label{tab:us-pliv}
\scriptsize\setlength{\tabcolsep}{2.2pt}
\begin{tabular}{@{}llrrrrrrrr@{}}
\toprule
\multicolumn{10}{l}{\emph{Panel A. Marginal first-stage Wald statistics and price elasticities}}\\
Learner & $F_{\rm base}$ & $F_{\rm int}$ & Const.\ $\widehat\beta$ & (SE) & $\widehat\beta_0$ & (SE) & $\widehat\beta_1$ & (SE) & $\widehat\eta_\star$\\
\midrule
Linear & 7,007.5 & 1,735.9 & $-0.714$ & (0.197) & $-0.721$ & (0.198) & $+0.803$ & (0.390) & 0.305 \\
PLNN & 7,023.5 & 1,693.6 & $-0.708$ & (0.197) & $-0.715$ & (0.198) & $+0.820$ & (0.395) & 0.309 \\
\midrule
\multicolumn{10}{l}{\emph{Panel B. PLNN welfare estimates in 2001 dollars per household per year}}\\
Model & Space & Method & CS loss & Local EV & Local CV & Revenue & Excess & Excess/rev. & $\widehat\sigma_U^2$\\
\midrule
No-IV & $\calH_{\mathrm{lin}+f}$ & U3 & 410.86 & 410.36 & 411.35 & 393.91 & 16.94 & 4.3\% & 0.3535 \\
Constant $\beta$ & $\calH_{\mathrm{lin}+f}$ & U3 & 401.80 & 401.33 & 402.27 & 377.15 & 24.64 & 6.5\% & 0.3536 \\
$\beta(y)$ & $\calH_4$ & DML & 403.78 & 403.32 & 404.23 & 382.25 & 21.52 & 5.6\% & 0.3575 \\
$\beta(y)$ & $\calH_4$ & U3 & 403.92 & 403.47 & 404.37 & 382.39 & 21.53 & 5.6\% & 0.3567 \\
$\beta(y)$ & $\calH_{\mathrm{lin}+f}$ & U3 & 404.29 & 403.84 & 404.74 & 382.74 & 21.55 & 5.6\% & 0.3547 \\
$\beta(y)$ & $\calH_{\mathrm{lin}+f}$ & JLOO & 404.28 & 403.83 & 404.74 & 382.73 & 21.55 & 5.6\% & 0.3547 \\
\bottomrule
\end{tabular}
\par\smallskip\noindent\parbox{\linewidth}{\footnotesize\emph{Notes.} First-stage statistics are marginal robust Wald statistics. For income-varying PLIV in $\calH_{\mathrm{lin}+f}$, DDML-U3 working standard errors (holding fitted slopes, $\widehat\eta_\star$, and $c$ fixed) are \$3.87 for CS loss, \$3.86 for local EV, \$3.88 for local CV, and \$0.29 for excess burden.}
\end{table}

Panel B of Table~\ref{tab:us-pliv} separates what drives economic magnitudes from what drives statistical debiasing. Identification and specification matter most for excess burden: ignoring endogeneity (No-IV) understates annual excess burden at \$16.94 ($4.3\%$ of revenue), constant-slope PLIV raises it to \$24.64 ($6.5\%$), and allowing income-varying elasticities settles it at \$21.55 ($5.6\%$ of \$382.74 in revenue, with CS loss of \$404.29 bracketed within \$0.46 by local EV and CV). By contrast, moving from first-order DML (\$403.78) to DDML-U3 (\$404.29) or DDML-JLOO (\$404.28) in $\calH_{\mathrm{lin}+f}$ shifts consumer surplus by only 51 cents (one-eighth of a standard error) and excess burden by 3 cents. Because $e^{h_0(X)}$ has moderate curvature and $n = 4{,}812$ is large, the calibrated RMSE for the surplus loss falls only from \$3.35 with DML to \$3.20 with enriched U3.

Table~\ref{tab:us-quartiles} highlights why annual dollars and income shares tell opposite incidence stories: bottom-quartile households (median income \$27,500) lose \$295.8 per year, or $1.23\%$ of income, whereas top-quartile households (median \$120,000) lose \$490.5 per year, or $0.46\%$ of income. At the same time, higher price elasticity in Q1 ($-1.325$ vs.\ $-0.117$ in Q4) concentrates excess burden disproportionately at the bottom ($12.7\%$ of revenue in Q1 vs.\ $1.8\%$ in Q4). Table~\ref{tab:us-heavy} reports the heavy-driver targeting entropy: in $\calH_{\mathrm{lin}+f}$, DDML-U3 lowers conditional entropy from $0.5008$ (DML) to $0.4953$ nats ($11.1\%$ reduction from $H_0$), and stabilized JLOO lowers it further to $0.4936$ nats ($11.4\%$).

\begin{table}[!htbp]
\centering
\caption{Plug-in incidence of the 20\% gasoline tax by household income quartile (2001 US NHTS).}
\label{tab:us-quartiles}
\footnotesize\setlength{\tabcolsep}{4pt}
\begin{tabular}{@{}lrrrrrr@{}}
\toprule
Income quartile (median) & $\widehat\beta(y)$ & (SE) & CS (\$/yr) & CS/income & Excess (\$/yr) & Excess/rev.\\
\midrule
Q1 (\$27,500) & $-1.325$ & (0.398) & 295.8 & 1.23\% & 33.2 & 12.7\% \\
Q2 (\$52,500) & $-0.794$ & (0.212) & 384.3 & 0.76\% & 27.3 & 7.6\% \\
Q3 (\$72,500) & $-0.530$ & (0.193) & 426.0 & 0.61\% & 20.5 & 5.0\% \\
Q4 (\$120,000) & $-0.117$ & (0.300) & 490.5 & 0.46\% & 8.7 & 1.8\% \\
\bottomrule
\end{tabular}
\par\smallskip\noindent\parbox{\linewidth}{\footnotesize\emph{Notes.} Elasticities are evaluated at each quartile's median income using the joint PLIV covariance matrix. Dollar figures are quartile means from the cross-fitted PLNN demand pilot.}
\end{table}

\begin{table}[!htbp]
\centering
\caption{Conditional entropy for heavy gasoline use ($> 2{,}000$ gallons per year, 2001 US NHTS).}
\label{tab:us-heavy}
\footnotesize\setlength{\tabcolsep}{3pt}
\begin{tabular}{@{}llrrrrrrr@{}}
\toprule
 & & \multicolumn{3}{c}{Mean entropy score (nats)} & & \multicolumn{3}{c}{Reduction from $H_0$ (\%)}\\
\cmidrule(lr){3-5}\cmidrule(lr){7-9}
Learner & Space & DML & U3 & JLOO & U3 SE & DML & U3 & JLOO\\
\midrule
Logistic & $\calH_4$ & 0.4998 & 0.4966 & 0.4960 & 0.0077 & 10.3 & 10.8 & 10.9 \\
Logistic & $\calH_{\mathrm{lin}+f}$ & 0.4998 & 0.4930 & 0.4912 & 0.0078 & 10.3 & 11.5 & 11.8 \\
PLNN & $\calH_4$ & 0.5008 & 0.4994 & 0.4991 & 0.0078 & 10.1 & 10.3 & 10.4 \\
PLNN & $\calH_{\mathrm{lin}+f}$ & 0.5008 & 0.4953 & 0.4936 & 0.0078 & 10.1 & 11.1 & 11.4 \\
\bottomrule
\end{tabular}
\par\smallskip\noindent\parbox{\linewidth}{\footnotesize\emph{Notes.} $H_0 = 0.5570$ nats is the unconditional heavy-driver entropy ($24.5\%$ share). Stabilized JLOO clips $48$ and $112$ of $4{,}812$ logistic updates, and $27$ and $76$ PLNN updates, in $\calH_4$ and $\calH_{\mathrm{lin}+f}$ respectively.}
\end{table}

\subsection{Calibrated laboratory on the NHTS covariates}\label{sec:us-mc}

\begin{figure}[!htbp]
\centering
\includegraphics[width=0.96\linewidth]{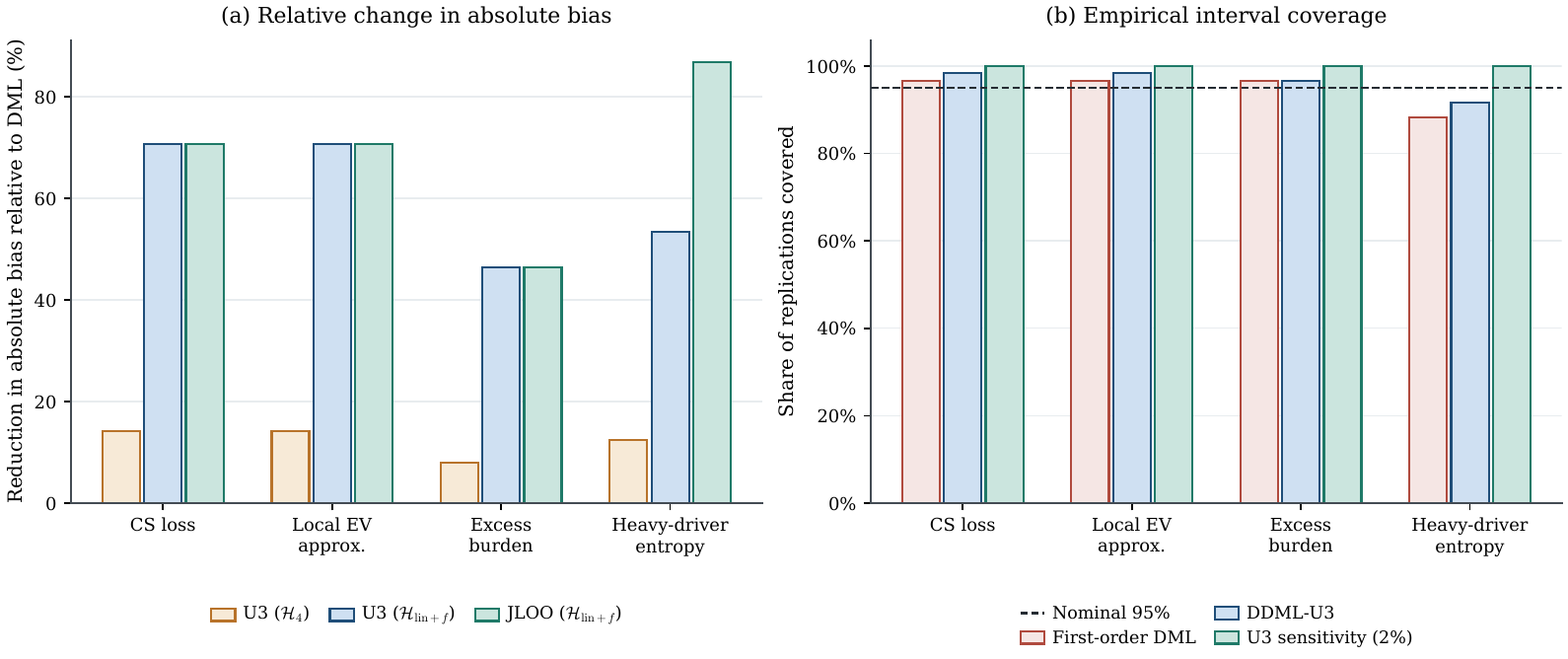}
\caption{2001 US gasoline calibrated laboratory (60 replications, $n = 4{,}812$). (a) Change in absolute bias relative to DML. (b) Empirical 95\% coverage for DML, DDML-U3 jackknife, and DDML-U3 sensitivity intervals ($q_Y = 2\%$).}
\label{fig:us-mc}
\end{figure}

Holding the $4{,}812$ NHTS households and fitted structural slopes fixed, we simulate 60 replications of $Y^* = h_0(X) + U$ (with Gaussian disturbance variance $0.3547$) and Bernoulli heavy-driver indicators. Figure~\ref{fig:us-mc} and Table~\ref{tab:us-mc} confirm both lessons of the benchmark. For the five welfare measures, first-order DML's bias is modest in dollar terms ($-\$0.805$ on a $\$404.76$ CS loss), so DDML-U3 and DDML-JLOO cut bias by $46\%$--$73\%$ ($-\$0.236$ for CS loss) while trimming RMSE by $3\%$--$4\%$ and keeping working coverage at $96.7\%$--$98.3\%$. Where curvature is sharper, the gains are much larger: for residual variance $\sigma_U^2$, enriched U3 cuts bias by $82\%$ ($+0.0035$ to $+0.0006$) and lifts coverage from $90.0\%$ to $95.0\%$. For heavy-driver entropy, U3 cuts bias by $53\%$ and stabilized JLOO cuts bias by $87\%$ ($+0.0051$ to $+0.0007$), with sensitivity intervals at $q_Y = 2\%$ reaching $96.7\%$--$100.0\%$ coverage across all seven targets. (Across the 60 draws, clipping affects $0.4\%$ of updates in $\calH_4$ and $2.3\%$ in $\calH_{\mathrm{lin}+f}$ out of $288{,}720$. Removing clipping in $\calH_{\mathrm{lin}+f}$ degrades JLOO bias to $+0.0111$ and RMSE to $0.0190$, underscoring the value of boundary stabilization.)

\begin{table}[!htbp]
\centering
\caption{2001 US NHTS calibrated laboratory (60 replications, fixed policy calibrations).}
\label{tab:us-mc}
\scriptsize\setlength{\tabcolsep}{2pt}
\begin{tabular}{@{}llrrrrrrrrr@{}}
\toprule
 & & \multicolumn{3}{c}{Bias} & \multicolumn{3}{c}{RMSE} & \multicolumn{3}{c}{95\% Coverage (\%)}\\
\cmidrule(lr){3-5}\cmidrule(lr){6-8}\cmidrule(lr){9-11}
Target ($\theta_0$) & Space & DML & U3 & JLOO & DML & U3 & JLOO & DML & U3 & U3 sens.\\
\midrule
CS loss & $\calH_4$ & $-0.805$ & $-0.691$ & $-0.691$ & 3.348 & 3.290 & 3.290 & 96.7 & 96.7 & 100.0 \\
(404.76) & $\calH_{\mathrm{lin}+f}$ & $-0.805$ & $-0.236$ & $-0.237$ & 3.348 & 3.202 & 3.201 & 96.7 & 98.3 & 100.0 \\
\addlinespace[1pt]
Local EV & $\calH_4$ & $-0.801$ & $-0.688$ & $-0.687$ & 3.340 & 3.282 & 3.282 & 96.7 & 96.7 & 100.0 \\
(404.31) & $\calH_{\mathrm{lin}+f}$ & $-0.801$ & $-0.235$ & $-0.235$ & 3.340 & 3.194 & 3.194 & 96.7 & 98.3 & 100.0 \\
\addlinespace[1pt]
Local CV & $\calH_4$ & $-0.809$ & $-0.695$ & $-0.694$ & 3.357 & 3.298 & 3.298 & 96.7 & 96.7 & 100.0 \\
(405.21) & $\calH_{\mathrm{lin}+f}$ & $-0.809$ & $-0.237$ & $-0.238$ & 3.357 & 3.209 & 3.209 & 96.7 & 98.3 & 100.0 \\
\addlinespace[1pt]
Revenue & $\calH_4$ & $-0.745$ & $-0.636$ & $-0.635$ & 3.171 & 3.116 & 3.117 & 96.7 & 96.7 & 100.0 \\
(383.26) & $\calH_{\mathrm{lin}+f}$ & $-0.745$ & $-0.204$ & $-0.204$ & 3.171 & 3.035 & 3.034 & 96.7 & 98.3 & 100.0 \\
\addlinespace[1pt]
Excess burden & $\calH_4$ & $-0.060$ & $-0.055$ & $-0.055$ & 0.225 & 0.222 & 0.222 & 96.7 & 96.7 & 96.7 \\
(21.50) & $\calH_{\mathrm{lin}+f}$ & $-0.060$ & $-0.032$ & $-0.032$ & 0.225 & 0.218 & 0.218 & 96.7 & 96.7 & 100.0 \\
\addlinespace[1pt]
Residual variance & $\calH_4$ & $+0.0035$ & $+0.0030$ & $+0.0030$ & 0.0084 & 0.0081 & 0.0081 & 90.0 & 90.0 & 96.7 \\
(0.3547) & $\calH_{\mathrm{lin}+f}$ & $+0.0035$ & $+0.0006$ & $+0.0006$ & 0.0084 & 0.0075 & 0.0075 & 90.0 & 95.0 & 96.7 \\
\addlinespace[1pt]
Driver entropy & $\calH_4$ & $+0.0051$ & $+0.0045$ & $+0.0044$ & 0.0096 & 0.0094 & 0.0094 & 88.3 & 86.7 & 98.3 \\
(0.4960) & $\calH_{\mathrm{lin}+f}$ & $+0.0051$ & $+0.0024$ & $+0.0007$ & 0.0096 & 0.0087 & 0.0088 & 88.3 & 91.7 & 100.0 \\
\bottomrule
\end{tabular}
\par\smallskip\noindent\parbox{\linewidth}{\footnotesize\emph{Notes.} Units are 2001 dollars per household per year for welfare measures, squared log-gallons for residual variance, and nats for entropy. U3 sens.\ uses $q_Y = 2\%$ (widening upward for CS, CV, and revenue, downward for residual variance and entropy, and two-sided for local EV and excess burden).}
\end{table}

\section{Automobile Markups and Consumer Welfare in the BLP Data}\label{sec:blp}

Our final application illustrates how higher-order debiasing integrates into structural industrial organization, using the \citet{blp1995} dataset of $2{,}217$ automobile product-years across 26 firms and 20 annual US markets (1971--1990). Average base-model list price is \$11,761 (in 1983 dollars) and inside goods average $10.8\%$ of the market. We first recover price sensitivities, multiproduct Bertrand markups, and annual market welfare indices using partially linear IV, then evaluate a fixed-price product welfare index, unobserved quality dispersion, and top-share predictability using DDML-U3 and DDML-JLOO.

\subsection{Price sensitivity, Bertrand markups, and annual market indices}\label{sec:blp-markups}

Let $s_{jt}$ denote product $j$'s share in year $t$, $s_{0t} := 1 - \sum_j s_{jt}$ the outside share, and $P_{jt}$ price in thousands of 1983 dollars. Writing the demand price slope as $a(X_{jt}) := \alpha_0 + \alpha_1 A_{jt}^{\rm ac}$, which allows price sensitivity to differ by whether air conditioning is standard ($A_{jt}^{\rm ac} \in \{0,1\}$), we estimate the partially linear logit demand equation
\begin{equation}\label{eq:blp-pliv}
 \delta_{jt} := \log(s_{jt}/s_{0t}) = a(X_{jt}) P_{jt} + h_0(X_{jt}) + \xi_{jt}, \qquad \E[\xi_{jt} \mid Z_{jt}, X_{jt}] = 0,
\end{equation}
controlling for horsepower per unit of weight, standard air conditioning, miles per dollar, vehicle size, and a time trend. Alongside the eight classic BLP own- and rival-firm instruments, we construct 16 differentiation instruments following \citet{gh2019} (counts of models within one standard deviation and mean squared standardized distances by ownership group). Using five product-level folds to residualize on $X$, a ridge first-stage prediction $\widehat{p}$ supplies the instruments $(\widehat{p}, A^{\rm ac}\widehat{p})$ (first-stage squared $t$-statistics $228.3$ and $196.5$).

Under multiproduct Nash--Bertrand pricing with ownership matrix $\Omega_t$ and logit Jacobian $J_{jk,t} := \partial s_{jt}/\partial P_{kt} = a_{kt} s_{jt}(\ind\{j=k\} - s_{kt})$ (where $a_{kt} := a(X_{kt})$), equilibrium markups satisfy $P_t - mc_t = -(\Omega_t \odot J_t')^{-1} s_t$, with $\odot$ denoting the elementwise product and $mc_t$ the vector of marginal costs. Holding product qualities fixed, we compare annual market welfare across three price vectors (observed prices, a 10\% uniform price increase, and marginal-cost pricing) via the scaled \citet{mcfadden1978} log-sum index $\mathcal{I}_t(p) := (1000 / a_{\mathrm{eff},t})\log[1 + \sum_j \exp\{\delta_{jt} + a_{jt}(p_j - P_{jt})\}]$, where $a_{\mathrm{eff},t} := (\sum_j s_{jt} |a_{jt}|)/\sum_j s_{jt}$ sets a 1983-dollar scale.

\begin{figure}[!htbp]
\centering
\includegraphics[width=0.96\linewidth]{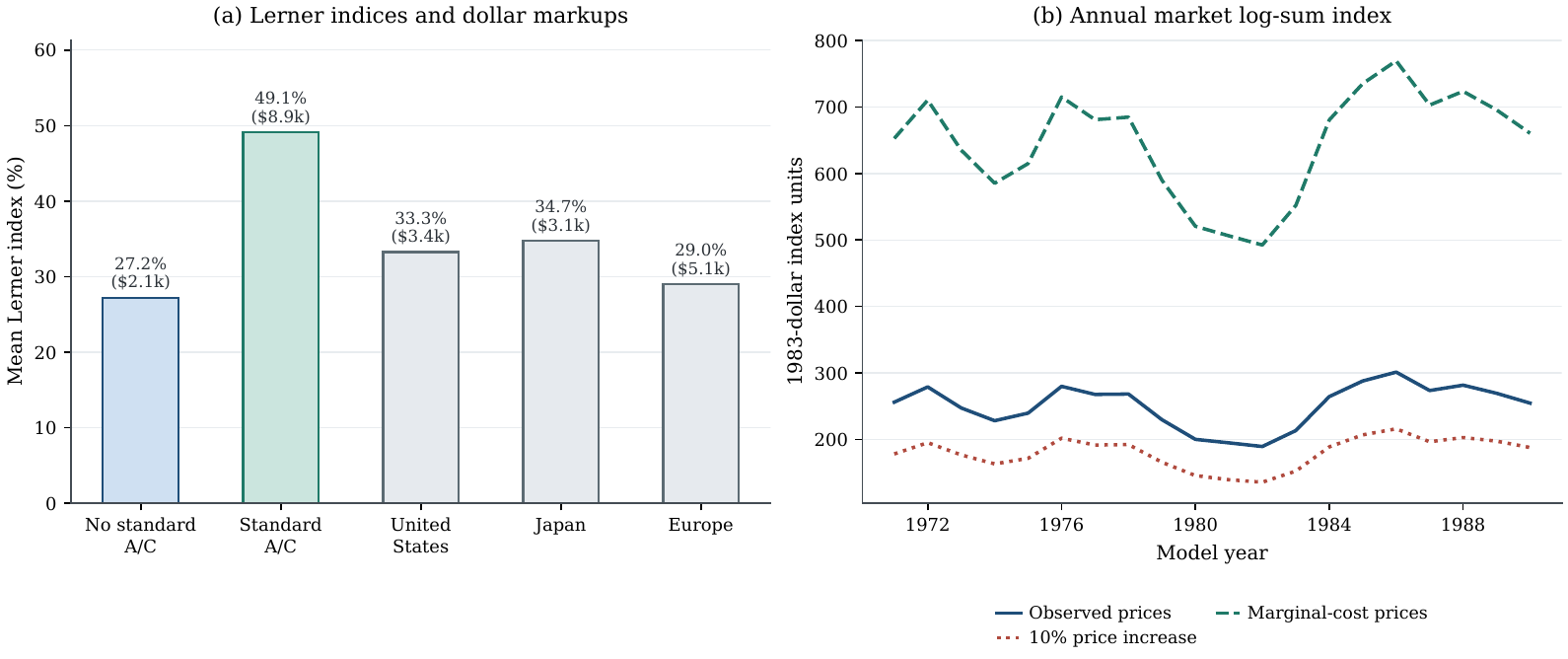}
\caption{US automobiles, 1971--1990 ($n = 2{,}217$ product-years). (a) Model-implied Bertrand markups in 1983 dollars and Lerner indices by standard air conditioning and origin. (b) Plug-in annual scaled market log-sum indices (without confidence bands) under segment-specific PLIV slopes at observed prices, 10\% higher posted prices, and fitted marginal costs.}
\label{fig:blp-welfare}
\end{figure}

\begin{table}[!htbp]
\centering
\caption{BLP automobile price slopes, equilibrium markups, and annual market log-sums.}
\label{tab:blp-pliv}
\scriptsize\setlength{\tabcolsep}{2.2pt}
\begin{tabular}{@{}lrrrrrrr@{}}
\toprule
Specification & $\widehat\alpha_0$ (SE) & $\widehat\alpha_1$ (SE) & Elast. & Markup (\$) & Lerner & $\mathcal{I}_t(P)$ & Changes$^{a}$ \\
\midrule
No-IV, common slope & $-0.1067$ (0.0056) & --- & $-1.25$ & 9,563 & 108.6\% & 1,071 & $-87$ / $+1{,}665$ \\
PLIV, common slope & $-0.1809$ (0.0128) & --- & $-2.13$ & 5,640 & 64.0\% & 632 & $-85$ / $+982$ \\
PLIV, segment slopes & $-0.4989$ (0.0635) & $+0.3864$ (0.0643) & $-3.81$ & 3,724 & 32.5\% & 251 & $-71$ / $+394$ \\
\bottomrule
\end{tabular}
\par\smallskip\noindent\parbox{\linewidth}{\footnotesize\emph{Notes.} PLNN estimates across $2{,}217$ product-years. Slope SEs reflect product-row variation (ignoring within-year or persistent-product dependence). The linear learner gives base first-stage squared $t = 523.2$ and segment slopes $-0.2248$ and $+0.1573$. $^{a}$Average annual changes in the scaled log-sum at 10\% higher posted prices and at fitted marginal costs. Markups are in 1983 dollars per vehicle.}
\end{table}

\begin{table}[!htbp]
\centering
\caption{BLP model-implied markups by standard air conditioning and origin (segment PLIV).}
\label{tab:blp-seg}
\footnotesize\setlength{\tabcolsep}{3.5pt}
\begin{tabular}{@{}lrrrrrr@{}}
\toprule
Group & $n$ & Price (\$) & Elast. & Markup (\$) & Lerner & Marginal cost (\$) \\
\midrule
No standard A/C & 1,681 & 8,496 & $-4.23$ & 2,061 & 27.2\% & 6,436 \\
Standard A/C & 536 & 22,001 & $-2.48$ & 8,942 & 49.1\% & 13,059 \\
\midrule
United States & 1,308 & 9,612 & $-3.57$ & 3,353 & 33.3\% & 6,259 \\
Japan & 381 & 8,612 & $-3.35$ & 3,135 & 34.7\% & 5,478 \\
Europe & 528 & 19,359 & $-4.74$ & 5,070 & 29.0\% & 14,289 \\
\bottomrule
\end{tabular}
\par\smallskip\noindent\parbox{\linewidth}{\footnotesize\emph{Notes.} Product-year averages under the segment PLIV model in 1983 dollars per vehicle.}
\end{table}

Tables~\ref{tab:blp-pliv} and~\ref{tab:blp-seg} and Figure~\ref{fig:blp-welfare} show how identification and segment heterogeneity govern implied market power. Without instruments, the common-slope fit gives an implausible average Lerner index of $108.6\%$ (implying negative marginal costs). Instrumenting with a common slope lowers the average Lerner index to $64.0\%$, and allowing price sensitivity to vary with standard air conditioning brings it to an estimated $32.5\%$ (mean markup \$3,724): \$2,061 ($27.2\%$ Lerner) for cars without standard air conditioning versus \$8,942 ($49.1\%$) for luxury models with standard air conditioning. Under the segment specification, the annual market index averages $251$ units, falling by $71$ units under a 10\% posted-price increase and rising by $394$ units at marginal-cost pricing. Implied marginal costs are negative for $1{,}337$ of $2{,}217$ products without instruments, $201$ with a common IV slope, and none with segment-specific IV slopes (a cost-side diagnostic that does not by itself establish instrument validity).

\subsection{Fixed-price welfare index and calibrated laboratory}\label{sec:blp-mc}

Observed prices $P_{jt}$ covary with unobserved product quality $\xi_{jt}$. To construct a clean scalar debiasing target free of endogenous-price weighting, we form price-adjusted mean utility $Y^* := \delta - a(X)P$ (with $\E[Y^* \mid X] = h_0(X)$) and evaluate expected consumer welfare at a common reference price $p_\star = 12$ (\$12,000). Fixing average menu size $\bar{J} = 110.85$, quality scale $c_\xi = \exp(\widehat{\sigma}_\xi^2 / 2) = 2.518$, and dollar scale $\kappa := 1000 / \overline{|\widehat{a}(X)|}$, we define the product-level inclusive-value index and its 10\% price-increase loss:
\[
 V(p) := \kappa\,\E\bigl[\log\{1 + \bar{J} c_\xi \exp(\widehat{a}(X)p + h_0(X))\}\bigr], \qquad
 L(p_\star) := V(p_\star) - V(1.10\,p_\star),
\]
alongside the unobserved quality variance $\sigma_\xi^2$ and the conditional entropy $H_{\rm top}$ of a model landing in the top quartile of its market's share distribution (marginal entropy $0.5642$ nats).

On the observed BLP data in $\calH_{\mathrm{lin}+f}$, first-order DML, DDML-U3, and stabilized DDML-JLOO yield $V(12) = 266.46$, $270.22$, and $268.65$ (U3 SE $28.35$), and $L(12) = 64.24$, $63.66$, and $64.36$ (U3 SE $3.74$), with $\calH_4$ giving similar point estimates ($268.94$ and $62.60$ for U3, and $267.12$ and $63.66$ for JLOO). For unobserved quality variance, DDML-U3 lowers the estimate from $1.9244$ (DML) to $1.8471$ ($1.8550$ for JLOO), and for top-share entropy it lowers the estimate from $0.4782$ to $0.4685$ nats ($0.4590$ for JLOO).

\begin{figure}[!htbp]
\centering
\includegraphics[width=0.96\linewidth]{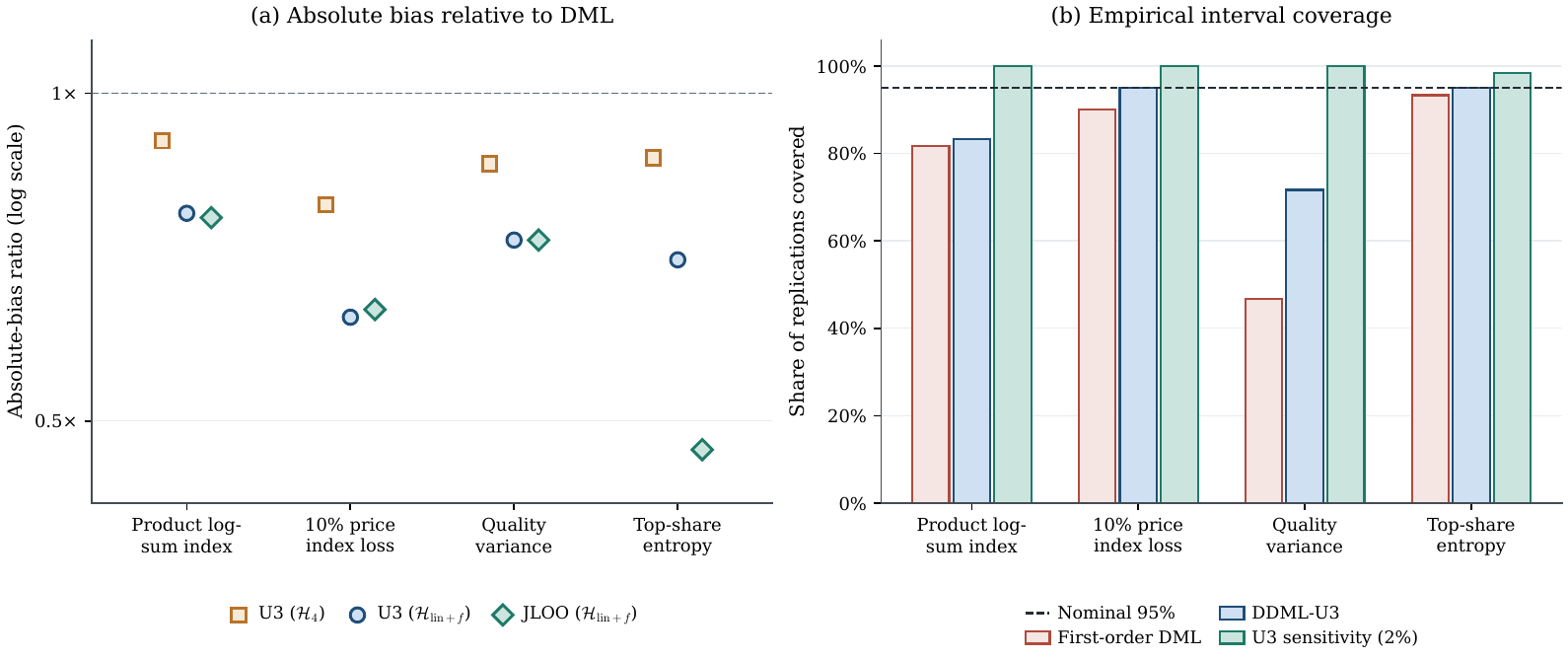}
\caption{BLP calibrated laboratory ($2{,}217$ product-years, 60 replications). (a) Absolute bias relative to DML on a logarithmic scale (1 denotes equal bias). (b) Empirical 95\% coverage under $\calH_{\mathrm{lin}+f}$.}
\label{fig:blp-mc}
\end{figure}

\begin{table}[!htbp]
\centering
\caption{BLP calibrated laboratory at a \$12,000 reference price (60 replications, PLNN).}
\label{tab:blp-mc}
\scriptsize\setlength{\tabcolsep}{1.8pt}
\begin{tabular}{@{}llrrrrrrrrr@{}}
\toprule
 & & \multicolumn{3}{c}{Bias} & \multicolumn{3}{c}{RMSE} & \multicolumn{3}{c}{95\% Coverage (\%)} \\
\cmidrule(lr){3-5}\cmidrule(lr){6-8}\cmidrule(lr){9-11}
Target ($\theta_0$) & Space & DML & U3 & JLOO & DML & U3 & JLOO & DML & U3 & U3 sens. \\
\midrule
Fixed-price log-sum & $\calH_4$ & $-14.12$ & $-12.77$ & $-12.70$ & 16.37 & 15.32 & 15.25 & 81.7 & 83.3 & 100.0 \\
(246.34) & $\calH_{\mathrm{lin}+f}$ & $-14.12$ & $-10.95$ & $-10.85$ & 16.37 & 14.19 & 14.12 & 81.7 & 83.3 & 100.0 \\
\midrule
10\% price-increase loss & $\calH_4$ & $-2.62$ & $-2.07$ & $-2.07$ & 3.39 & 2.93 & 2.93 & 90.0 & 95.0 & 100.0 \\
(61.95) & $\calH_{\mathrm{lin}+f}$ & $-2.62$ & $-1.63$ & $-1.66$ & 3.39 & 2.69 & 2.69 & 90.0 & 95.0 & 100.0 \\
\midrule
Quality variance & $\calH_4$ & $+0.1152$ & $+0.0992$ & $+0.0992$ & 0.1300 & 0.1151 & 0.1151 & 46.7 & 55.0 & 98.3 \\
(1.8471) & $\calH_{\mathrm{lin}+f}$ & $+0.1152$ & $+0.0845$ & $+0.0845$ & 0.1300 & 0.1017 & 0.1017 & 46.7 & 71.7 & 100.0 \\
\midrule
Top-share entropy & $\calH_4$ & $+0.0046$ & $+0.0040$ & $+0.0022$ & 0.0120 & 0.0120 & 0.0112 & 93.3 & 93.3 & 100.0 \\
(0.4836 nats) & $\calH_{\mathrm{lin}+f}$ & $+0.0046$ & $+0.0032$ & $-0.0022$ & 0.0120 & 0.0121 & 0.0110 & 93.3 & 95.0 & 98.3 \\
\bottomrule
\end{tabular}
\par\smallskip\noindent\parbox{\linewidth}{\footnotesize\emph{Notes.} Fixed covariates, 60 replications, two evaluation folds. U3 sens.\ applies a $q_Y = 2\%$ curvature budget (upward for $V(12)$, two-sided for $L(12)$, downward for quality variance and entropy). Units are 1983-dollar index units for $V(12)$ and $L(12)$, squared log-utility for quality variance, and nats for entropy.}
\end{table}

Figure~\ref{fig:blp-mc} and Table~\ref{tab:blp-mc} evaluate 60 calibrated replications (Gaussian quality shocks with variance $1.8471$ and Bernoulli top-share draws). In $\calH_{\mathrm{lin}+f}$, DDML-U3 cuts RMSE from $16.37$ to $14.19$ on the fixed-price log-sum, from $3.39$ to $2.69$ ($-21\%$) on the 10\% price-increase loss (raising coverage from $90.0\%$ to $95.0\%$), and from $0.1300$ to $0.1017$ ($-22\%$) on unobserved quality variance (raising unadjusted coverage from $46.7\%$ to $71.7\%$). Because unobserved quality dispersion is large ($\sigma_\xi^2 = 1.85$, meaning observed car attributes leave substantial quality variation unexplained), a low-dimensional working space leaves some residual bias intact. At the $2\%$ budgets, empirical coverage ranges from $98.3\%$ to $100.0\%$. For top-share entropy the allowance is $0.1276$ nats, about twelve times the observed U3 standard error of $0.0106$. For top-share entropy, where $7.1\%$--$8.3\%$ of simulated JLOO updates touch the $[0.02, 0.98]$ boundary, stabilized DDML-JLOO again achieves the lowest RMSE ($0.0110$ vs.\ $0.0120$ for DML).

\section{Cross-Study Synthesis and Practical Guidance}\label{sec:conclusion}

Table~\ref{tab:headline-summary} collects all 20 calibrated Monte Carlo experiments across the four datasets in the enriched working space $\calH_{\mathrm{lin}+f}$. Viewed together, the four studies indicate when higher-order debiasing matters most in practice and how to implement it reliably.

\begin{table}[!htbp]\centering\scriptsize
\caption{Cross-study Monte Carlo synthesis in the enriched working space $\calH_{\mathrm{lin}+f}$.}\label{tab:headline-summary}
\setlength{\tabcolsep}{2.9pt}\begin{tabular}{@{}lrrrrrrrrr@{}}\toprule
& \multicolumn{2}{c}{Abs.\ bias ($\Delta\%$)} & \multicolumn{2}{c}{RMSE ($\Delta\%$)} & \multicolumn{3}{c}{95\% Coverage (\%)} & \multicolumn{2}{c}{Mean width} \\
\cmidrule(lr){2-3}\cmidrule(lr){4-5}\cmidrule(lr){6-8}\cmidrule(l){9-10}
Target & U3 & JLOO & U3 & JLOO & DML & U3 & U3 sens. & U3 & U3 sens. \\ \midrule
\addlinespace[3pt]\multicolumn{10}{@{}l}{\emph{1991 SIPP 401(k) (Section~\ref{sec:sipp}, $n=9{,}915$, 60 replications)}} \\
CATE SD, transformed wealth & $-73$ & $-73$ & $-44$ & $-44$ & 85.0 & 100.0 & --- & 0.0934 & --- \\
Smoothed policy value & $-55$ & $-56$ & $-12$ & $-12$ & 88.3 & 91.7 & --- & 0.0530 & --- \\
Eligible take-up entropy & $-69$ & $-70$ & $-18$ & $-19$ & 90.0 & 93.3 & 98.3 & 0.0280 & 0.0390 \\
\addlinespace[3pt]\multicolumn{10}{@{}l}{\emph{1995 UK FES poverty targeting (Section~\ref{sec:ukfes}, $n=1{,}655$, 100 replications)}} \\
Entropy, food and fuel & $-47$ & $-62$ & $-16$ & $-17$ & 92.0 & 99.0 & 99.0 & 0.0590 & 0.0742 \\
Entropy, 7 shares + children & $+2$ & $-94$ & $+6$ & $-55$ & 55.0 & 82.0 & 95.0 & 0.0782 & 0.0957 \\
Seven shares, no children & $+13$ & $-86$ & $+22$ & $-40$ & 59.0 & 91.0 & 100.0 & 0.1478 & 0.2103 \\
Seven shares, children & $+20$ & $-89$ & $+29$ & $-44$ & 72.0 & 92.0 & 100.0 & 0.1329 & 0.1998 \\
Arm contrast, food and fuel & $+11$ & $+48$ & $-1$ & $-1$ & 91.0 & 96.0 & 100.0 & 0.1221 & 0.2350 \\
Arm contrast, seven shares & $-21$ & $+28$ & $+45$ & $+7$ & 92.0 & 99.0 & 100.0 & 0.2062 & 0.3356 \\
\addlinespace[3pt]\multicolumn{10}{@{}l}{\emph{2001 US NHTS gasoline demand (Section~\ref{sec:usgas}, $n=4{,}812$, 60 replications)}} \\
Marshallian surplus change & $-71$ & $-71$ & $-4$ & $-4$ & 96.7 & 98.3 & 100.0 & 16.07 & 17.54 \\
Equivalent variation & $-71$ & $-71$ & $-4$ & $-4$ & 96.7 & 98.3 & 100.0 & 16.04 & 18.95 \\
Compensating variation & $-71$ & $-71$ & $-4$ & $-4$ & 96.7 & 98.3 & 100.0 & 16.11 & 17.57 \\
Tax revenue & $-73$ & $-73$ & $-4$ & $-4$ & 96.7 & 98.3 & 100.0 & 15.55 & 16.94 \\
Marshallian excess burden & $-46$ & $-46$ & $-3$ & $-3$ & 96.7 & 96.7 & 100.0 & 1.06 & 1.21 \\
Residual variance & $-82$ & $-82$ & $-10$ & $-10$ & 90.0 & 95.0 & 96.7 & 0.0286 & 0.0358 \\
Heavy-driver entropy & $-53$ & $-87$ & $-10$ & $-8$ & 88.3 & 91.7 & 100.0 & 0.0308 & 0.0442 \\
\addlinespace[3pt]\multicolumn{10}{@{}l}{\emph{BLP automobiles (Section~\ref{sec:blp}, $n=2{,}217$, 60 replications)}} \\
Product inclusive-value index & $-22$ & $-23$ & $-13$ & $-14$ & 81.7 & 83.3 & 100.0 & 46.52 & 73.12 \\
Reference-price index loss & $-38$ & $-37$ & $-21$ & $-21$ & 90.0 & 95.0 & 100.0 & 11.55 & 23.81 \\
Quality variance & $-27$ & $-27$ & $-22$ & $-22$ & 46.7 & 71.7 & 100.0 & 0.2301 & 0.3164 \\
Top-share entropy & $-30$ & $-53$ & $+1$ & $-8$ & 93.3 & 95.0 & 98.3 & 0.0443 & 0.1718 \\
\bottomrule\end{tabular}
\par\smallskip\noindent\parbox{0.97\linewidth}{\footnotesize\emph{Notes.} The first four columns report percentage changes relative to first-order DML (negative entries denote reductions). All comparisons use the PLNN pilot and matched simulated draws. Coverage is the percentage of nominal 95\% intervals containing the calibrated truth. Mean widths are in the units of each target. A dash denotes a target without a specified sensitivity budget.}
\end{table}

Five practical considerations emerge from these experiments. First, curvature and signal-to-noise determine the magnitude of the gain. Deep debiasing produces its largest improvements on strongly curved functionals, including treatment-effect dispersion (401(k) transformed-wealth RMSE $-44\%$), residual or quality variance (NHTS bias $-82\%$, BLP RMSE $-22\%$), and multi-covariate classification entropy (UK FES RMSE $-55\%$). On smooth welfare functionals with moderate curvature and large samples, such as NHTS gasoline surplus, the reduction in RMSE is smaller ($4\%$ for gasoline surplus).

Second, DDML-U3 is a natural default for smooth unbounded or interior targets (such as variance, consumer surplus, or log-sum welfare), whereas stabilized DDML-JLOO can improve point estimation near $0$ or $1$. On quadratic, policy-value, and log-sum targets, DDML-U3 and DDML-JLOO agree closely, and DDML-U3 supplies exact $O(nk^2)$ delete-one jackknife standard errors without tuning a clipping rule. On bounded-domain functionals such as Shannon entropy with rich covariates and moderate sample size (UK FES seven-share poverty entropy levels), Taylor expansions around a biased pilot can lose precision, while stabilized DDML-JLOO reduces calibrated RMSE by $40\%$--$55\%$.

Third, augmenting the learned residual directions with bounded covariates ($\calH_{\mathrm{lin}+f}$) produces target-specific trade-offs: for transformed wealth in the SIPP, $\calH_4$ removes $20\%$ of DML dispersion bias whereas $\calH_{\mathrm{lin}+f}$ removes $73\%$, while in the UK study enrichment raises absolute U3 bias from $0.0261$ to $0.0287$ nats for direct full-basket entropy and from $0.0341$ to $0.0410$ for the childless arm. Retaining $\calH_4$ as a parsimonious benchmark remains useful when arm sample sizes per fold are small ($n_a \lesssim 300$) and U3 variance becomes sensitive to basis dimension.

Fourth, routine finite-sample diagnostics should accompany point estimates. Bounded transformations should be applied to heavy-tailed survey covariates before forming $\calH_k$, the maximum regression leverage $\max_i \Kh(X_i, X_i)$ should be inspected on each evaluation fold, and the share of clipped updates should be reported whenever stabilized JLOO is used.

Fifth, known curvature sign permits a one-sided allowance for the direct quadratic bias. Even an enriched low-dimensional working space can leave residual bias when unobserved noise is large, as in BLP quality variance (where unadjusted U3 coverage is $71.7\%$). Under the stated budgets, empirical coverage ranges from $95\%$ to $100\%$ across all 18 budgeted targets in Table~\ref{tab:headline-summary}, with the width increase governed by the target, its curvature scale, and (for arm comparisons) the propensity allowance. Extending these practical diagnostics to dynamic discrete-choice models, multi-stage structural estimators, and automated working-space selection remains a useful direction for future work.

\newpage
\appendix

\section{Implementation Details and Technical Notes}\label{app:implementation}

\subsection{Exact \texorpdfstring{$O(nk^2)$}{O(nk2)} counterfactual chain deletion}\label{app:chain}

For a counterfactual arm $D = d$ on fold $I_\ell$ in Algorithm~\ref{alg:ddml-u3}, write $D_{d,j} := \ind\{D_j = d\}$, $\psi_i := A_{\mathrm{bal},i}\phi'(\gh_i)$, $e_i := D_{d,i}\widehat{\varepsilon}_i$, and $K_{ij} := \Kh_d(Z_i, Z_j)$. Form the two endpoint sums $L_j := \sum_{i \ne j} \psi_i K_{ij}$ and $R_j := \sum_{i \ne j} e_i K_{ji}$, together with the coincident-endpoint term $C_{{\rm diag},j} := \sum_{i \ne j} \psi_i e_i K_{ji}^2$. The third-order chain sum is $C_3 := \sum_{j \in I_\ell} D_{d,j} (L_j R_j - C_{{\rm diag},j})$. Deleting observation $s \in I_\ell$ removes exactly the triples in which $s$ appears as the middle, left, or right index:
\begin{align}
\Delta C_{3,s} ={}& D_{d,s}(L_s R_s - C_{{\rm diag},s})
 + \psi_s \sum_{j \ne s} D_{d,j} K_{sj}(R_j - e_s K_{js}) \nonumber \\
 &+ e_s \sum_{j \ne s} D_{d,j} K_{js}(L_j - \psi_s K_{sj}).\label{eq:delete-chain-guide}
\end{align}
Because each kernel sum factors as a product of the basis matrix and a $k$-vector, and each squared-kernel sum factors as a quadratic form in a $k \times k$ cross-product, evaluating $\Delta C_{3,s}$ for all $s \in I_\ell$ requires $O(n_\ell k^2)$ operations. For cross-fit inference, the centered first projections must converge in $L^2(P)$ to the same population influence function (jointly across components for arm contrasts or multi-moment targets), justifying pooling fold variances with weights $(n_\ell / n)^2$.

\subsection{Sensitivity-interval formulas and calibration}\label{app:sensitivity}

Conditional on a generic training fold $\calT := \calT_{-\ell}$, let $r := g_0 - \gh$ and let $T$ denote the fitted kernel operator (integrating against $p_d\,dP_Z$ in arm $d$). For DDML-U3, the remaining direct quadratic bias is $-\tfrac{1}{2}\E[\phi''(X, \gh)\{(I - T)r\}^2 \mid \calT]$. Given a nonnegative residual-error budget $q_Y$, a training out-of-fold mean squared residual $s_Y^2$, and a reference curvature scale $\bar{M}_2$, the direct sensitivity assumption is
\begin{equation}\label{eq:guide-budget}
 \E\bigl[|\phi''(X, \gh)|\{(I - T)r\}^2 \mid \calT\bigr] \le q_Y \bar{M}_2 s_Y^2, \qquad
 B_{q_Y}^{\rm quad} := \frac{1}{2} q_Y \bar{M}_2 s_Y^2.
\end{equation}
When $\phi'' \ge 0$, the quadratic bias lies in $[-B_{q_Y}^{\rm quad}, 0]$. When $\phi'' \le 0$, it lies in $[0, B_{q_Y}^{\rm quad}]$. When curvature can change sign, both endpoints widen. When curvature varies,~\eqref{eq:guide-budget} imposes a curvature-weighted error bound rather than an unweighted mean squared error bound.

In a single counterfactual arm~$d$ with $a=p_d/\widehat p_d-1$, letting $\norm{\cdot}_2$ denote the conditional $L^2(P)$ norm given $\calT$, the leading mixed remainder is bounded by $\norm{a\phi'(\gh)}_2 \norm{(I - T)^2 r}_2$. Following \citet{sensitivity} and \citet{cs2026nonlinear}, we use the propensity-orthogonal calibration $s_\alpha^2 := \mathbb{P}_{\calT}[(2/\widehat{p}_d(Z) - \ind\{D = d\}/\widehat{p}_d(Z)^2)\,\phi'(Z, \gh_d(Z))^2]$ (floored at zero in finite samples). Given a budget $0 \le q_\alpha < 1$, imposing
\[
 \norm{a\phi'(\gh)}_2^2 \le \frac{s_\alpha^2 q_\alpha}{1 - q_\alpha}, \qquad
 \norm{(I - T)^2 r}_2^2 \le q_Y s_Y^2
\]
adds a symmetric allowance $B^{\rm mix} := s_Y s_\alpha \sqrt{q_Y q_\alpha / (1 - q_\alpha)}$ in each direction. For two arm bias intervals $[l_d, u_d]$, the arm difference has bias in $[l_1 - u_0, u_1 - l_0]$. Aggregating fold endpoints $[l, u]$ with weights $n_\ell / n$ and writing $z_{0.975} := \Phi^{-1}(0.975)$ yields the bias-aware 95\% interval
\[
 \bigl[\thh - z_{0.975}\,\widehat{\mathrm{SE}}_{\rm U3} - u, \quad \thh + z_{0.975}\,\widehat{\mathrm{SE}}_{\rm U3} - l\bigr].
\]
For fixed derivative weights, the calibration moment defining $s_\alpha^2$ is orthogonal in the propensity on an independent draw, and we use the empirical training scales as sensitivity inputs; the coverage guarantee in \citet[Proposition~5.11]{cs2026nonlinear} holds under the stated budgets together with a centered normal approximation, a relatively consistent standard error, and negligible unbudgeted bias.

\subsection{1991 SIPP pseudo-outcome drift and unclipped entropy checks}\label{app:sipp-drift}

In Section~\ref{sec:sipp}, the held-out augmented inverse-probability-weighted pseudo-outcome is
\begin{equation}\label{eq:sipp-pseudo}
 U := \widehat{\tau}(X) + \frac{D\{Y - \gh_1(X)\}}{\widehat{e}(X)} - \frac{(1 - D)\{Y - \gh_0(X)\}}{1 - \widehat{e}(X)}, \qquad \widehat{\tau} := \gh_1 - \gh_0,
\end{equation}
with $\widehat{e}$ clipped to $[0.05, 0.95]$. Conditional on the training fold $\calT$, $m_\calT(x) := \E[U \mid X = x, \calT]$ satisfies
\begin{equation}\label{eq:sipp-drift}
 m_\calT - \tau_0 = d_\calT, \qquad
 d_\calT := (\widehat{e} - e)\left\{\frac{\gh_1 - g_1}{\widehat{e}} + \frac{\gh_0 - g_0}{1 - \widehat{e}}\right\}.
\end{equation}
Thus propensity error enters only through its product with outcome-regression error. Scalar deep debiasing targets $\E[\phi(m_\calT(X)) \mid \calT]$, which differs from $\E[\phi(\tau_0(X))]$ by $\E[d_\calT \mid \calT]$ for the mean, $2\E[\tau_0 d_\calT \mid \calT] + \E[d_\calT^2 \mid \calT]$ for the second moment, and at most $\E[|d_\calT| \mid \calT]$ for the smoothed policy value (since $0 \le \phi_{\rm pol}' \le 1$). Whenever $\norm{d_\calT}_2 = o_p(n^{-1/2})$ on each fold and $\norm{\tau_0}_2 < \infty$, all three centering differences are $o_p(n^{-1/2})$. Joint cross-fit inference further requires the trained first projections for $\phi$ and $\mu$ to converge jointly in $L^2$ to $\phi(\tau_0) - \E[\phi(\tau_0)] + \phi'(\tau_0) R_0$ and $\tau_0 - \mu + R_0$, where $R_0 := D(Y - g_1)/e - (1 - D)(Y - g_0)/(1 - e)$. For eligible take-up entropy, applying smooth-update theory to stabilized JLOO requires clipping to be negligible at the inferential scale, and Sections~\ref{sec:sipp-results} and~\ref{sec:sipp-mc} compare the estimates with a fourth-order Taylor continuation outside $[0.02, 0.98]$.

For the covariate homogeneity test, assume i.i.d.\ households with finite positive covariate variances, let $Z$ denote the population-standardized covariates, and write $U_0 := \tau_0 + R_0$ with $Z(U_0 - \mu)$ having finite nonsingular covariance. If each fold satisfies $\|(1 + \|Z\|)(U - U_0)\|_2 = o_p(1)$ and $\|\E[Z d_\calT \mid \calT]\| = o_p(n^{-1/2})$, then centered fold errors vanish by conditional variance bounds while the second condition controls their conditional means. Under homogeneity $\E[Z(U_0 - \mu)] = 0$, so estimating covariate scales has no first-order effect and sample-mean centering introduces only second-order estimation products; the multivariate central limit theorem and consistency of $\widehat{S}$ then yield the $\chi^2_9$ null limit.

\subsection{UK FES and BLP sensitivity-radius calibrations}\label{app:uk-sens}

In the 1995 UK FES sensitivity calculations (Table~\ref{tab:uk-mc}), $s_Y^2$ is the mean squared inner-fold prediction residual (within the relevant arm for arm targets), $\bar{M}_2$ is the mean absolute entropy curvature at training pilot probabilities, and $B_{q_Y}^{\rm quad} = \tfrac{1}{2} q_Y \bar{M}_2 s_Y^2$ gives the downward extension. For arm $d$, $s_\alpha^2$ is the empirical Riesz-norm calibration---the training mean of $(2/\widehat{p}_d - \ind\{D = d\}/\widehat{p}_d^2)\,H'(\gh_d)^2$, floored at zero \citep{sensitivity,cs2026nonlinear}---giving symmetric mixed allowance $B_d^{\rm mix} = s_Y s_\alpha \sqrt{q_Y q_\alpha / (1 - q_\alpha)}$, downward extension $B_{q_Y,d}^{\rm quad} + B_d^{\rm mix}$, and upward extension $B_d^{\rm mix}$.

In the BLP sensitivity calculations (Table~\ref{tab:blp-mc}), the squared residual-error budget is $0.02$ times the training-fold variance of $Y^* := \delta - \widehat{a}(X)P$ (and $0.02 / 4$ for the binary top-share target). Curvature bounds are $\kappa / 4$ (upward) for $V(12)$, $\kappa \min\{1/4, \, 0.10\, p_\star \max_x |\widehat{a}(x)| / (6\sqrt{3})\}$ (two-sided) for $L(12)$, $2$ (downward) for quality variance, and $1 / (0.02 \cdot 0.98)$ (downward) for top-share entropy.

\section{Additional Empirical Robustness Checks}\label{app:robustness}

\subsection{1995 UK FES partially linear IV Engel-curve check}\label{app:uk-pliv}

To check whether measurement error or endogeneity in total expenditure distorts the standardized children budget-share contrasts in Table~\ref{tab:uk-cf-shares}, Table~\ref{tab:uk-pliv} compares uninstrumented and partially linear IV slopes in the Working--Leser Engel curve
\[
 W_g = \gamma_g \log(\text{expenditure}) + h_g(\text{children}) + U_g, \qquad
 \E[U_g \mid \log(\text{head earnings}), \text{children}] = 0,
\]
instrumenting log total expenditure with log gross earnings of the household head following \citet{bck2007} (first-stage slope $0.4329$, robust SE $0.0227$, $F = 362.9$). Although instrumenting shifts the food Engel slope from $-0.1080$ to $-0.0809$ and the leisure slope from $+0.1317$ to $+0.1422$, the estimated children contrast changes very little across all seven goods (for food, $+5.62$ pp without IV vs.\ $+5.42$ pp with PLIV, SE $0.41$).

\begin{table}[!htbp]
\centering
\caption{1995 UK FES: PLIV Engel-curve slopes and IV-adjusted children effects (log head earnings instrument).}
\label{tab:uk-pliv}
\footnotesize\setlength{\tabcolsep}{4.5pt}
\begin{tabular}{@{}lrrrr@{}}
\toprule
Good & No-IV slope (SE) & PLIV slope (SE) & No-IV kids (pp) & PLIV kids (SE, pp) \\
\midrule
Food & $-0.1080$ (0.0047) & $-0.0809$ (0.0089) & $+5.62$ & $+5.42$ (0.41) \\
Fuel & $-0.0432$ (0.0020) & $-0.0400$ (0.0040) & $+0.96$ & $+0.93$ (0.17) \\
Leisure & $+0.1317$ (0.0086) & $+0.1422$ (0.0151) & $-1.96$ & $-2.04$ (0.63) \\
Motor & $-0.0420$ (0.0052) & $-0.0361$ (0.0106) & $-1.33$ & $-1.37$ (0.47) \\
Alcohol & $+0.0004$ (0.0032) & $-0.0104$ (0.0062) & $-2.16$ & $-2.08$ (0.33) \\
Catering & $+0.0037$ (0.0032) & $+0.0059$ (0.0059) & $-0.42$ & $-0.43$ (0.29) \\
Fares & $+0.0037$ (0.0027) & $+0.0089$ (0.0058) & $-0.81$ & $-0.85$ (0.24) \\
\bottomrule
\end{tabular}
\par\smallskip\noindent\parbox{\linewidth}{\footnotesize\emph{Notes.} Within each children group, training-fold means residualize the outcome, expenditure, and instrument for the held-out fold. Standard errors for PLIV children contrasts account for expenditure-slope estimation via the joint influence function.}
\end{table}

\end{document}